\documentclass{aa}
\usepackage{graphicx}
\usepackage{multirow}
\usepackage{xcolor}
\newcommand{\panellabel}[1]{\llap{\raisebox{0.245\textwidth}{\colorbox{white}{\footnotesize (#1)}}\hspace{0.03\textwidth}}}
\usepackage{bm}
\usepackage{txfonts}
\usepackage[colorlinks=true, citecolor=blue, linkcolor=black, urlcolor=black, filecolor=black]{hyperref}
\usepackage{verbatim}
\usepackage{lscape}

\usepackage{soul}
\usepackage{placeins}
\usepackage{booktabs}
\usepackage{xcolor}
\usepackage[normalem]{ulem}

\usepackage{xcolor}
\usepackage[normalem]{ulem}

\usepackage{amssymb}
\usepackage{pifont}
\usepackage{amsmath}

\begin{document} 

    \title{EWOCS-X: Interstellar extinction and  photometric evidence of CO ice in  the direction of the supermassive star cluster Westerlund 1
    }
    \titlerunning{EWOCS-X: Interstellar extinction and  photometric evidence of CO ice in  the direction of Westerlund 1}
    \authorrunning{Cusimano et al.}

   \author{V. Cusimano
   \inst{1,2}, 
   M. G. Guarcello
   \inst{2},
   V. Almendros-Abad
   \inst{2},
   A. Ginsburg
   \inst{3},
   C. Argiroffi
   \inst{1,2},
   M. Andersen
   \inst{4},
   A. Bayo
   \inst{4},
   R. Bonito
   \inst{2},
   K. Muzic
   \inst{5},
   C. Ordenes-Huanca
    \inst{6,7},
    E. Sabbi
    \inst{8,9},
    S. Sciortino
    \inst{2},
    A. S. Tramuto
    \inst{1,2} 
          }
        \institute{Department of Physics and Chemistry, University of Palermo, Piazza del Parlamento 1, 90134 Palermo, Italy \\
        \email{vincenzo.cusimano@inaf.it}
        \and Istituto Nazionale di Astrofisica (INAF) – Osservatorio Astronomico di Palermo, Piazza del Parlamento 1, 90134 Palermo, Italy 
        \and Department of Astronomy, University of Florida, PO Box 112055, Florida, USA
        \and European Southern Observatory, Karl-Schwarzschild-Str. 2, D-85748, Garching bei Munchen, Germany
        \and Instituto de Astrofísica e Ciências do Espaço, Faculdade de Ciências, Universidade de Lisboa, Portugal
        \and Instituto de Astrofísica, Pontificia Universidad Católica de Chile, Casilla 306, Santiago 7820436, Chile
        \and Departamento de Astronomía, Universidad de Concepción, Casilla 160-C, Concepción, Chile
        \and  Gemini Observatory/NSF NOIRLab, 950 N. Cherry Ave., Tucson, AZ 85719, USA
        \and
        Steward Observatory, University of Arizona, 933 North Cherry Avenue, Tucson, AZ 85721, USA
        }
        
   \date{Received XX; accepted YY}
  \abstract
   {Westerlund 1 is one of the most studied supermassive star clusters in the Milky Way. Because of its location in the Galactic plane, the cluster suffers from high extinction, which is important to study in order to constrain its fundamental parameters, such as age, distance, and membership. 
   Thanks to the observations of the James Webb Space Telescope, it is now possible to construct a high–spatial–resolution map of the interstellar medium along the line of sight.
}
  {In this paper, the tenth in the Extended Westerlund 1 and 2 Open Clusters Survey (EWOCS) series, we present JWST/NIRCam narrowband observations of Westerlund 1 to characterize the 3D distribution of the interstellar medium in the direction of the cluster.}
   {Analyzing the variations in the [F150W]-[F200W] color of the stellar content along the line of sight of the cluster, we derived an extinction map. We then studied CO absorption features using the [F444W]-[F466N] color combination. In order to estimate the stratification of absorbing material along the line of sight, we applied Gaussian mixture models together with the Bayesian information criterion to divide the observed sources in the color-color diagram [F277W]-[F444W] versus [F150W]-[F200W] into subpopulations with a similar $A_V$. By analyzing the spatial distribution of each population, we reconstructed the 3D distribution of the interstellar medium along the line of sight and quantified the corresponding increase in $A_V$ that they produce.}
   {The interstellar medium in the direction of Westerlund~1 appears highly inhomogeneous and patchy. We confirm the presence of a west-to-east extinction gradient across the field. We find that the extinction of Westerlund~1 is around a value of $A_V \simeq 10$~mag with a spread that places the $A_V$ of its members from $\simeq 9$~mag to $\simeq 12$~mag. We identify three regions in the JWST/NIRCam field of view where the extinction in the V band is $A_V > 20$~mag, and they also show photometric evidence of CO ice absorption features. One of these regions falls within the JWST/MIRI images, correlated with a dark cloud-like structure. This dark cloud is consistent with being associated with a structure in the proximity of the cluster. This suggests the presence of a cold molecular cloud with an estimated mass between $5~\mathrm{M}_\odot$ and $11~\mathrm{M}_\odot$  for which we find photometric evidence consistent with CO ice absorption features in the environment of Westerlund~1.}
{}
    \maketitle
\section{Introduction}
\label{intro}
The advent of the James Webb Space Telescope (JWST; \citealt{Gardner}) has enabled the study of very distant and highly extinguished stellar clusters in unprecedented detail. Its infrared sensitivity and angular resolution allow us to probe the innermost obscured regions of our Galaxy, tracing their stellar content and the associated interstellar medium (ISM).\\
\indent
Westerlund~1 (Wd1; \citealt{1961AJ.....66T..57W}) is the most massive young cluster known in the Milky Way, with an estimated mass ranging between $5\times 10^4~\mathrm{M}_\odot$ and $10^5~\mathrm{M}_\odot$ \citep{2005A&A...434..949C,Andersen_2017,Gennaro}, leading to its classification as a supermassive star cluster \citep{Zwart}. It is located in the constellation of Ara, centered at coordinates $\mathrm{RA}_{\mathrm{J}2000} = 16^{\mathrm{h}}47^{\mathrm{m}}04^{\mathrm{s}}$, $\mathrm{DEC}_{\mathrm{J}2000} = -45^{\circ}51'05''$. Wd1 contains a rich population of massive and evolved stars, including numerous Wolf–Rayet stars, as well as blue, yellow, and red supergiants 
(\citealp{2005A&A...434..949C,2009A&A...507.1585R,Negueruela_2010,2020A&A...635A.187C,EWOCSII,EWOCSIV}). These stars, together with past supernova explosions within the cluster, as supported by the presence of the magnetar CXO~J164710.2$-$455216 \citep{Kavanagh:20116v}, make Wd1 a unique laboratory to study how massive stars influence the surrounding environment.\\
\indent
Due to its location in the Galactic plane, the spatial distribution of the ISM around Wd1 and along the line of sight is highly complex, characterized by large extinction variations and a patchy distribution of obscuring material \citep{Daminelli,Negueruela_2022}.  The high extinction ($A_V = 10.8$~mag; \citealt{Negueruela_2010}) and distance make the determination of the cluster parameters challenging. Based on Gaia Data Release 2 (DR2) parallaxes \citep{2018A&A...616A...1G}, \citet{Negueruela_2022} estimated a distance to Wd1 of $4.23^{+0.23}_{-0.21}$~kpc. The age of the cluster remains subject to uncertainties; indeed, different methods have estimated its age within a range between 5~Myr \citep{Kudryavtseva}, based on isochrone fitting, and $10.2$~Myr \citep{Beasor_2021}, based on red supergiant luminosities. Recently, a new study has presented a robust estimate of the age of Wd1 based on the main-sequence turnoff, with a value of $5.5 \pm 1.0$~Myr \citep{2026A&A...708A.209C}. Throughout this work, we adopt an age of 5 Myr for the cluster.\\
\indent
JWST/Near Infrared Camera (NIRCam; \citealt{2023PASP..135b8001R}) offers the possibility, through narrowband filters, to isolate specific emission and absorption features tracing the ISM, such as the CO features at $4.675~\mu\text{m}$. This allows us to investigate the physical properties of the dust, such as its temperature, along with the interaction between the most massive stars, the cluster, and the environment.

In particular, CO is the second most abundant molecular species in cold interstellar regions after H$_2$ \citep{Herbst}. In dense molecular clouds, CO freezes out onto dust grain surfaces when sufficiently high densities are reached, and the gas is shielded from the UV radiation field. This process becomes efficient at densities $n \gtrsim 10^5~\mathrm{cm}^{-3}$ and $A_V \gtrsim 3~\mathrm{mag}$, with rapid freeze-out occurring at $A_V \gtrsim 9~\mathrm{mag}$ \citep{Boogert_2015}. Because CO is one of the most volatile ice species, it remains in the solid phase only at low temperatures ($T \lesssim 20~\mathrm{K}$). Under these conditions, CO ice is generally associated with the densest and most shielded regions of molecular clouds, such as dense cores and the earliest stages of star formation \citep{Bergin_2007,Rathborne_2010}.

In this work, we present and analyze the JWST/NIRCam narrowband observations of Wd1 to perform a detailed study of the spatial distribution of the ISM along the line of sight toward the cluster. This paper is organized as follows: in Sect.~\ref{observations}, we describe the JWST/NIRCam observations, data reduction, and the photometry used to obtain the catalog for each narrow filter. In Sect.~\ref{Extinction map chapter}, we present the individual star extinction map using the color combination $\text{[F150W]-[F200W]}$. In Sect.~\ref{CO_chapter}, we present the identification of photometric CO ice absorption features using the color combination $\text{[F444W]-[F466N]}$. In Sect.~\ref{spatial_distribution_chapter}, we discuss the spatial distribution of the ISM with respect to that of the CO ice. In Sect.~\ref{MIRI_observations}, we analyze the JWST/Mid-Infrared Instrument (MIRI; \citealt{Ressler_2015,Wright_2023}) images at $7.7~\mu\text{m}$ where we find the presence of a dark cloud-like structure in the proximity of the cluster. In Sect. \ref{idrogen_column}, we estimate the hydrogen column density $N(H)$ and mass, and we discuss the possible origins of this dark cloud. Finally, in Sect.~\ref{conclusions}, we summarize the results and present the conclusions.
\section{Observations, data reduction, and photometry}
\label{observations}
\begin{figure}[t!]
    \centering
    \includegraphics[width=\columnwidth]{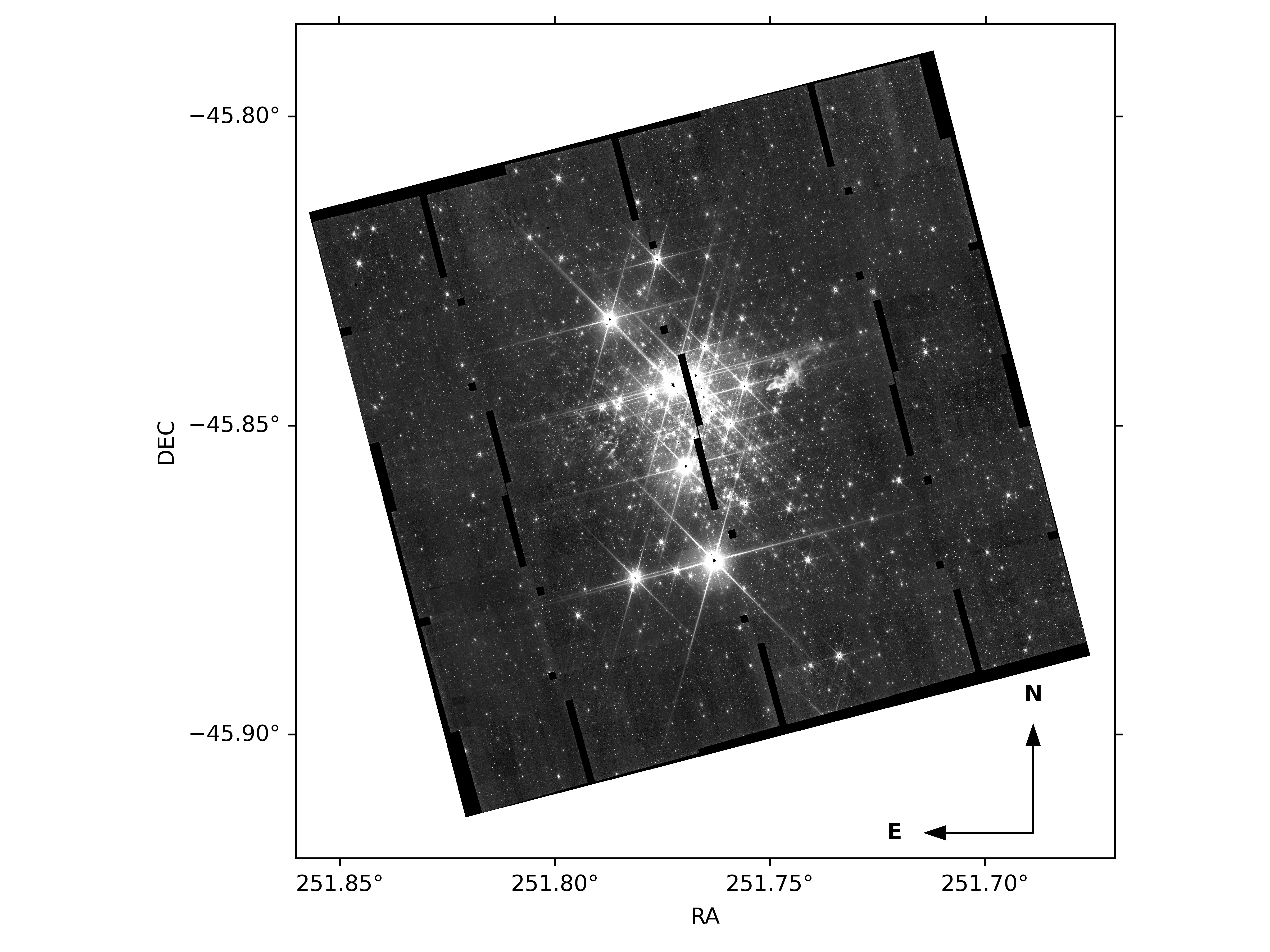}
    \caption{JWST/NIRCam image of Westerlund~1 in the F187N filter. The field of view is $6 \times 6\,\text{arcmin}$, which at the cluster distance of 4.23 kpc, corresponding to an area of $7.4\times 7.4$ pc.} 
    \label{F187N}
\end{figure}

The data used in this work were obtained as part of the Extended Westerlund 1 and 2 Open Clusters Survey (EWOCS) project (GO-1905, P.I.: M.~G.~Guarcello). In this program, deep photometric observations were obtained using a $1\times3$ fullbox-2TIGHTGAPS primary dither pattern combined with standard subpixel dithers, covering a $\sim 6 \times 6\,\text{arcmin}^2$. The data reduction for both wide (F115W, F150W, F200W, F277W, F444W) and narrowband filters (F164N, F187N, F212N, F323N, F405N, F466N) is described in \citet{guarcello2024ewocsiiijwstobservationssupermassive}. In this paper, we present the photometric procedure adopted for the narrowband filters listed in Tab.~\ref{tab_parametri_dolphot}.  
Figure ~\ref{F187N} shows the mosaic in the F187N filter, whereas the mosaics in the other narrowband filters are presented in Appendix~\ref{Appendice_A}.

We performed point spread function (PSF) photometry using DOLPHOT \citep{2000PASP..112.1383D, 2016ascl.soft08013D}, a PSF photometry package that is particularly suited for crowded regions. DOLPHOT performs photometry on the Stage 2 (\texttt{cal.fits}) images using the Stage 3 mosaics as a reference for source detection and image alignment.
DOLPHOT provides PSF libraries that were calculated using WebbPSF \footnote{\url{https://webbpsf.readthedocs.io/en/stable/index.html}} \citep{perrin12,perrin14}. We adopted the parameters for source detection and photometry recommended in \citet{weisz24} and in the DOLPHOT manual\footnote{\url{http://americano.dolphinsim.com/dolphot/dolphotNIRCAM.pdf}} for both the short- and long-wavelength filters, including prescriptions for PSF and sky fitting, aperture corrections, and image alignment strategies.
Photometry was performed on all sources above the predefined minimum signal-to-noise threshold (\texttt{sigPSF} parameter), which was fixed at 5 following the same recommendations.

Most of the detected sources present in the raw catalog are spurious, detected along the spikes of bright stars as shown in \citet{guarcello2024ewocsiiijwstobservationssupermassive} and \citet{weisz24}. 
DOLPHOT provides several photometry quality metrics that can be used to clean the catalogs, to maximize the completeness of real point sources while minimizing contamination from spurious sources present in the raw catalog \citep{warfield23}. The most relevant metrics are sharpness and  crowding. The sharpness quantifies how much the observed profile of a source deviates from the ideal PSF and can be used to distinguish point sources from extended objects or artifacts. For an ideal stellar profile, the sharpness value is expected to be as close to zero as possible. Consequently, we applied a standard quality cut by restricting the squared sharpness ($\text{sharpness}^2$) below a specific threshold.

The crowding measures how much the photometry of a source is impacted by nearby sources, which is the most important parameter for excluding spurious detections along the spikes of bright stars. Due to the different shape of the PSF, which changes as a function of the wavelength, DOLPHOT detects a different number of sources along the spikes. To take this into account, we adopted different crowding values across the filters, whereas the $\text{sharpness}^2$ was set at 0.06 for all filters. We tested different combinations of these parameters with the aim of obtaining a catalog as complete as possible with minimal contamination from spurious sources. The parameter values adopted are reported in Tab.~\ref{tab_parametri_dolphot}.

\begin{figure}[hbt!]
    \centering
    \includegraphics[width=0.49\textwidth]{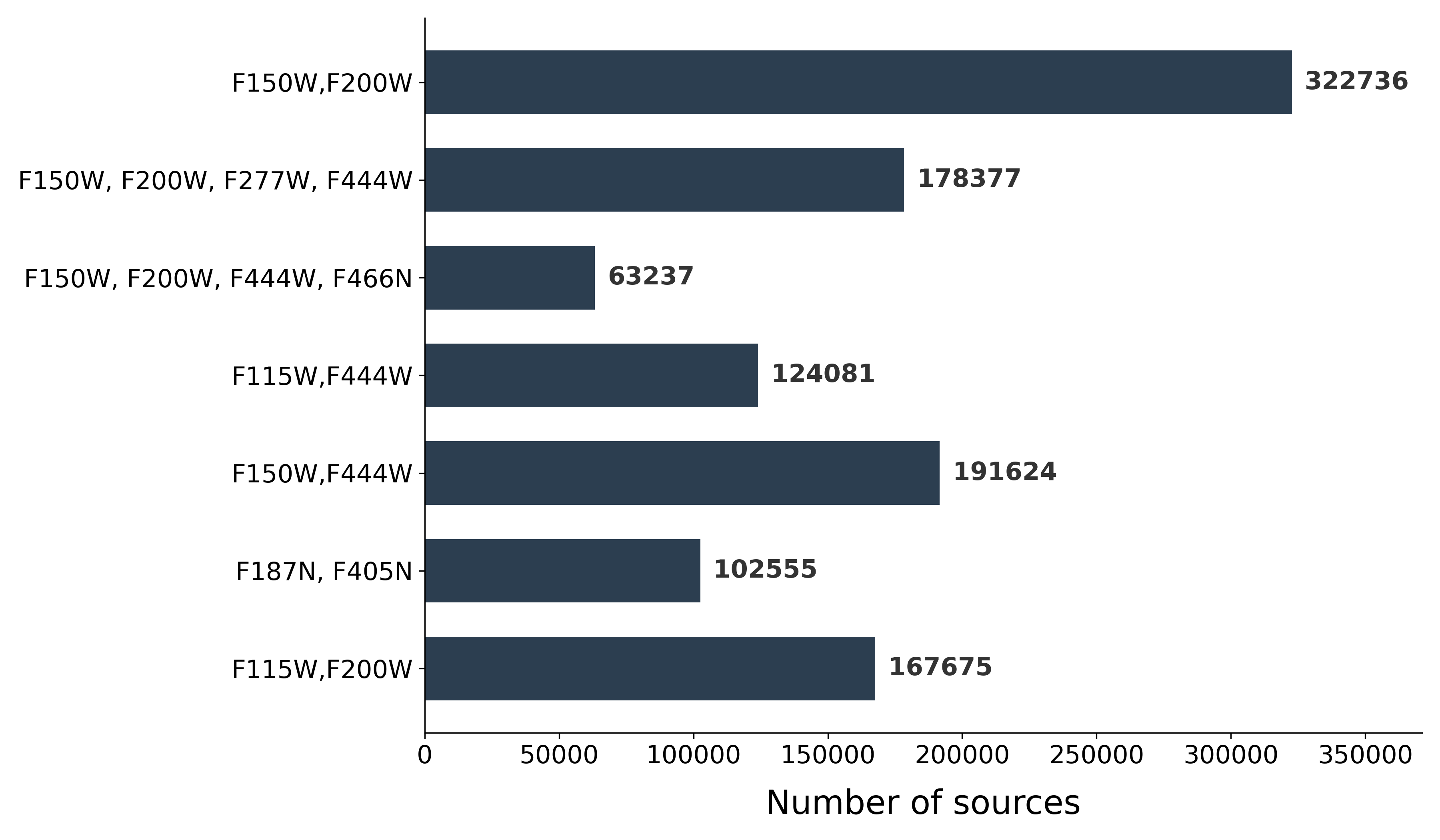}
    \caption{Distribution of the detected sources across different filter combinations. Labels indicate the number of sources which have counterparts in those specific filters combinations. }
    \label{counterpart_filters}
\end{figure}

We matched each clean catalog of the narrow filters with clean catalogs of all available wide filters by cross-matching them with a maximum separation of $0.05''$. This threshold was chosen from the nearest-neighbor separation distribution in order to exclude spurious sources that survived the catalog cleaning using DOLPHOT photometry quality metrics. A source was included in the final catalog if its counterpart is detected in at least two filters in any band. This procedure allowed us to obtain a final catalog with 438159 sources. Figure ~\ref{counterpart_filters} summarizes the number of sources in our catalog that exhibit a counterpart in specific filter combinations. The magnitude distributions of each narrow-filter catalog are shown in Appendix \ref{Appendix_B}.
\begin{table*}[t!]
\caption{Narrowband filters presented in this work and parameters adopted for the cleaning procedure.}       
\label{tab_parametri_dolphot}      
\centering                                 
\begin{tabular}{c c c c c c c c}
\hline\hline
Filter & Tracer & $\lambda_-$ ($\mu\text{m}$) & $\lambda_+$ ($\mu\text{m}$) & $\text{Sharpness}^2$ & Crowding & $N_{\text{clean}}$ & $N_{\text{final}}$ \\
\hline
F164N & \ion{Fe}{II} & 1.635 & 1.653 & 0.06 & 0.4 & 296714 & 165868 \\
F187N & $\text{Pa}\,\alpha$ & 1.863 & 1.885 & 0.06 & 0.1 & 176132 & 150291 \\
F212N & $\text{H}_2$   & 2.109 & 2.134 & 0.06 & 0.3 & 262323 & 177271 \\
F323N & $\text{H}_2$   & 3.217 & 3.255 & 0.06 & 0.4 & 188932 & 141502 \\
F405N & $\text{Br}\,\alpha$ & 4.030 & 4.076 & 0.06 & 0.3 & 158016 & 123129 \\
F466N & CO             & 4.629 & 4.681 & 0.06 & 0.4 & 116042 & 85644 \\
\hline
\end{tabular}
\tablefoot{In this table, the following are indicated: the spectral features targeted by each filter, the lower and upper wavelength limits, the parameters used to clean the raw catalog obtained from the photometry procedure, the number of sources obtained after this cleaning procedure, and the number of sources in the final matched catalog that have a counterpart in the corresponding filter.}
\end{table*}

\section{Analysis}
\subsection{2D extinction map from stellar colors}
\label{Extinction map chapter}
\begin{figure}[hbt!]
    \centering
    \includegraphics[width=\columnwidth]{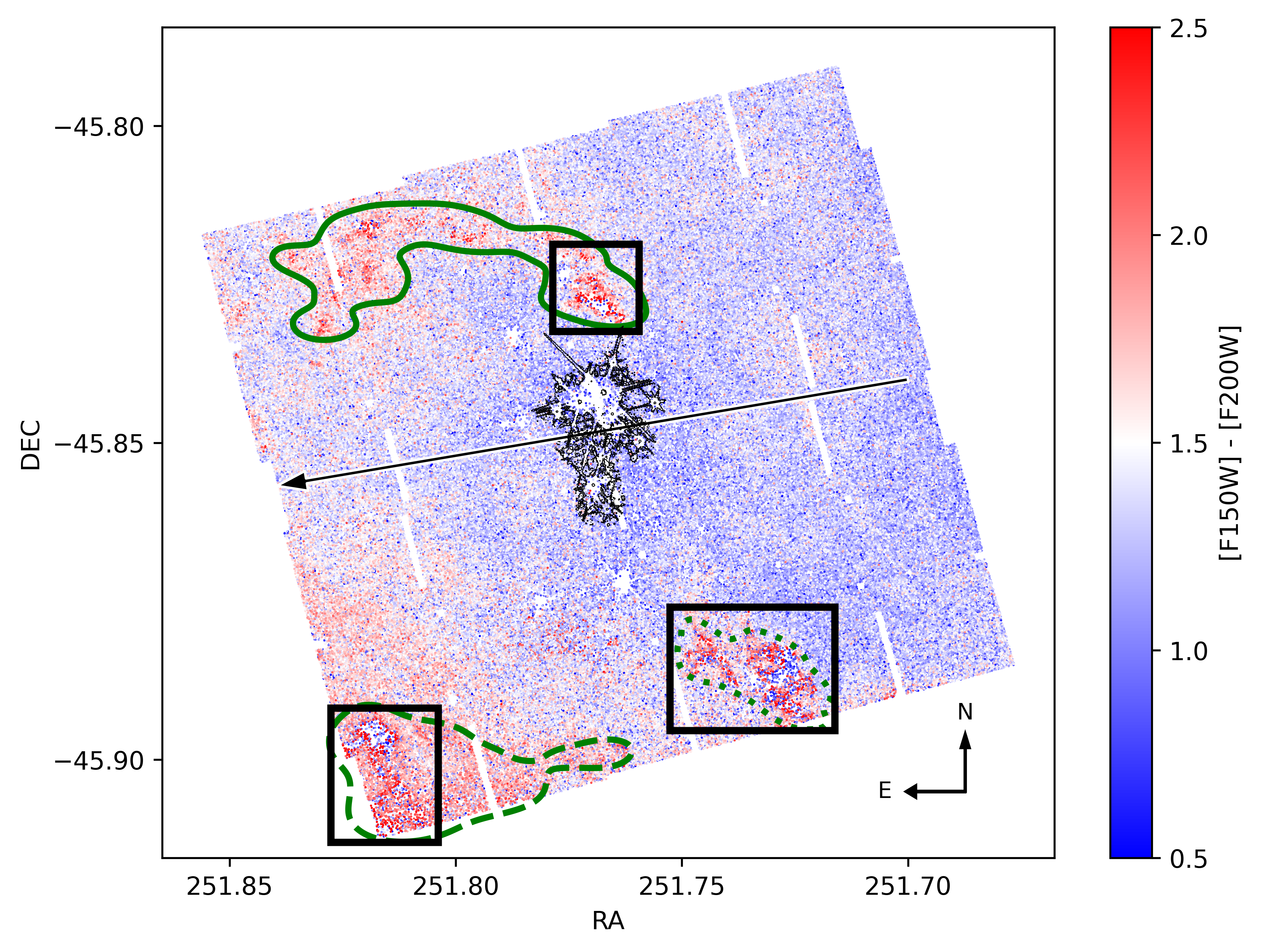}
    \caption{Spatial distribution of detected sources with a counterpart in F150W and F200W, color-coded by their $\text{[F150W]-[F200W]}$ color. Redder colors correspond to higher extinction, while bluer colors indicate lower extinction. The black arrow indicates the direction of the extinction gradient, pointing toward increasing values. The green contours highlight three regions dominated by sources with $\text{[F150W]-[F200W]} \ge 2$ mag.  The three black squares are specific regions where there is a concentration of sources with $\text{[F150W]-[F200W]} \ge 2.5$ mag. The black contours in the central part delimit the region where we observe a lack of sources due to the presence of the brightest stars.}
    \label{RA-DEC}
\end{figure}

To build a detailed extinction map of Wd1, we considered the $\text{[F150W]-[F200W]}$ color to trace the presence of dust. This color is selected because it is the most complete color combination, as indicated in Fig. \ref{counterpart_filters} with 74\% of the sources present in the final catalog having a counterpart in both filters. We know that this color is sensitive to both stellar evolutionary phases and interstellar extinction, but we expect the latter to be the main factor contributing to the variation  of this color. This is because the stellar population along this line of sight is spatially homogeneous, meaning that any observed spatial variations in the [F150W]-[F200W] color can be primarily  attributed to extinction.\\
\indent
In Fig. \ref{RA-DEC} we present the spatial distribution of the detected sources, color-coded according to their $\text{[F150W]-[F200W]}$ color. The black contours in the central region delimit the area excluded from our analysis due to a lack of sources caused by diffraction spikes and saturated stars, which prevent the detection of sources.\\
\indent
The map reveals a patchy distribution and a west-to-east gradient in the $\text{[F150W]-[F200W]}$ color, with most sources having $\text{[F150W]-[F200W]} > 2~\text{mag}$ located in the eastern field of view (FoV). To quantify this large-scale trend, we performed a plane fitting with a $3\sigma$ outlier rejection based on the median absolute deviation (MAD). This yields a total gradient of $\sim$0.05~mag/arcmin along the direction of the black arrow, with a root mean square (RMS) residual of 0.26~mag. Since the total color variation across the field ($\sim$0.3~mag) exceeds this local scatter, the gradient represents the dominant large-scale physical trend. This result is consistent with the extinction pattern reported by \citet{Daminelli}.
Our analysis reaches fainter and more highly extinguished sources, providing a more detailed view of the extinction structure that stands out from the previously reported large-scale trend. In particular, the map shown in Fig. \ref{RA-DEC} reveals three regions where highly extinguished sources are concentrated. The highest-extinction parts (highlighted by black squares) contain 88\% (284 out of 321) of the sources with $\text{[F150W]-[F200W]} \ge 2.5~\text{mag}$. These regions are surrounded by larger extinguished regions, delimited by green contours which contain 68\% of the total sources with $\text{[F150W]-[F200W]} \ge 2~\text{mag}$. These features indicate dense dust concentrations that deviate from the overall trend, pointing to a more complex and inhomogeneous structure of the ISM across the field. In the northeastern part of the FoV, highlighted by a continuous green contour, an apparently coherent high-extinction structure is visible; we refer to this feature as ``the arch,'' which appears to be linked with one of the regions inside the black square.
\subsection{CO ice absorption}
\label{CO_chapter}

To investigate the presence of CO ice, we focus on its absorption feature at $ 4.675~\mu\text{m}$, which is not a single narrow line but a broad solid-state absorption band whose shape depends on the ice environment. \citet{Boogert_2015} showed that the observed profiles can be described by three components: a main contribution near $4.673~\mu\text{m}$ (CO-rich, or apolar, ice), a broader red component peaking near $4.681~\mu\text{m}$ (polar ice), and a blue shoulder near $4.665~\mu\text{m}$. The F466N filter overlaps all three of these components, making it sensitive to the presence of CO ice along the line of sight.\\
\indent
The F466N filter also includes the hydrogen recombination lines $\text{Pf}\beta$ ($4.653~\mu\text{m}$) and $\text{Hu}\epsilon$ ($4.673~\mu\text{m}$). While CO gas contributes mainly through a combination of narrow ro-vibrational lines that affect only limited portions of the bandpass, and therefore cannot by itself account for a broad reduction of the F466N flux \citep{Ginsburg_2023}, CO ice produces a broad absorption band that reduces the flux across the full F466N bandpass, including the wavelengths of the hydrogen lines. An excess of absorption in CO ice bands can be revealed by the $\text{[F444W]-[F466N]}$ color combination, taking advantage of the fact that F466N is contained within the F444W bandwidth.

\begin{figure*}[hbt!]
    \centering
    \includegraphics[width=0.82\textwidth]{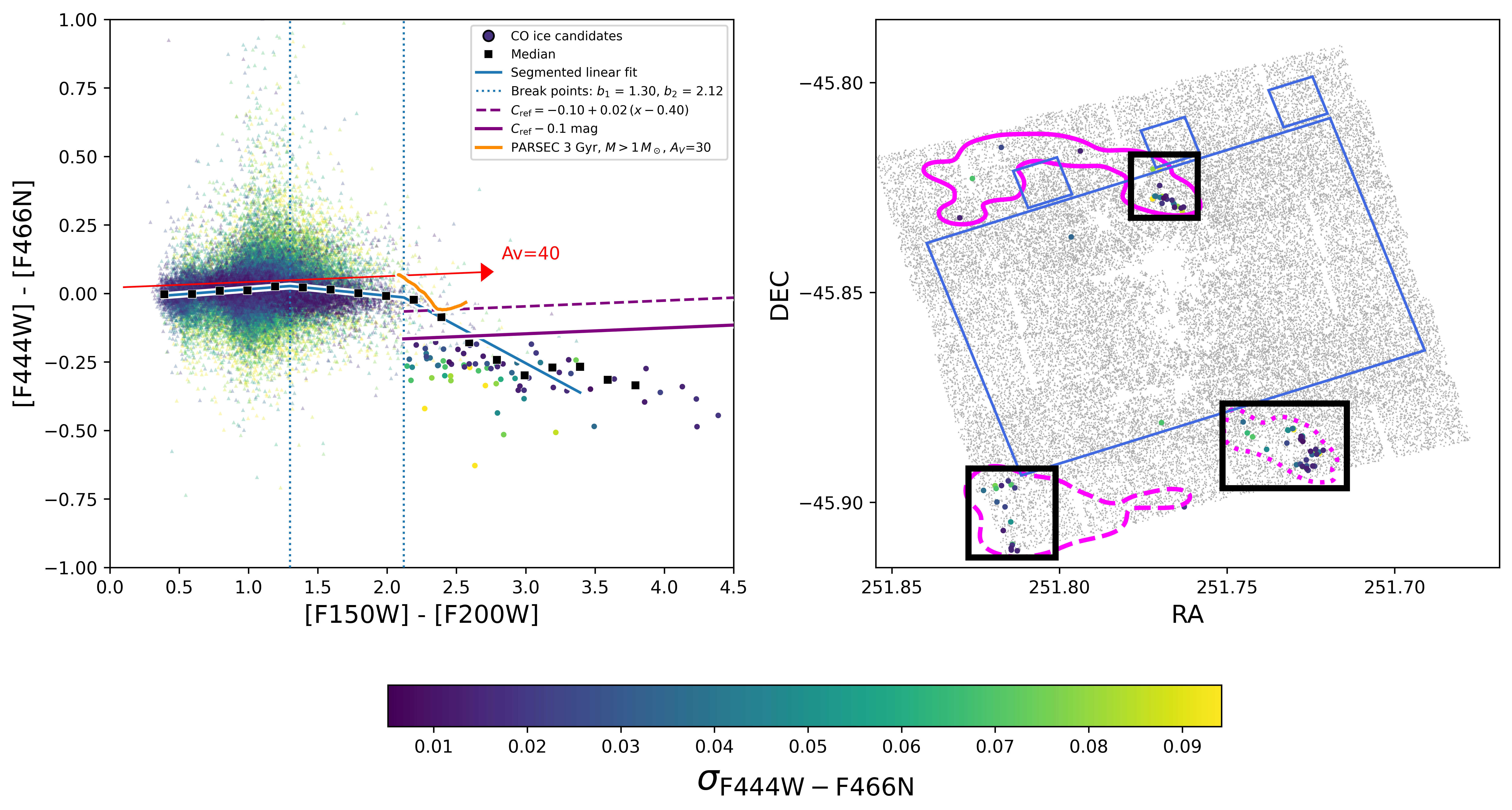} 
\caption{Left panel: $\text{[F150W]-[F200W]}$ vs. $\text{[F444W]-[F466N]}$ CCD. In this diagram, we plot only the sources with a photometric error in $\text{[F444W]-[F466N]} < 0.1~\text{mag}$. The red vector represents an extinction vector of $A_V = 40~\text{mag}$. Black squares show the median [F444W]-[F466N] color in 0.2 mag wide bins of [F150W]-[F200W]. The blue solid line is the continuous segmented linear fit to the medians of the bins, and the blue dotted vertical lines mark the two break points, $b_1=1.30$ mag and $b_2=2.12$ mag. The violet dashed line shows the reference color $C_{\rm ref}$ of an ice-free star, derived from the star of the 3 Gyr PARSEC isochrone with the bluest [F444W]-[F466N] color, reddened along the extinction vector, and the violet solid line marks the selection threshold $C_{\rm ref}-0.1$ mag. The orange line is the 3 Gyr PARSEC isochrone (main sequence, subgiant, and red giant branches, $M\geq1\,M_\odot$) reddened by $A_V=30$ mag. All sources in the catalog are plotted as triangles, whereas the sources that satisfy the selection criterion for CO ice candidates are shown as dots (76 sources in total). These sources shift toward redder colors along the x-axis while simultaneously becoming bluer along the y-axis. Right panel: Spatial distribution of the sources from the left panel. The blue lines delimit the JWST/MIRI FoV which at the distance of 4.23 kpc spans an area of 4.3$\times$4.9 pc. We plot the CO ice candidates selected in the left panel as color-coded dots. In gray are indicated the other sources from the catalog. We plot in magenta the same contour shown in Fig. \ref{RA-DEC}, whereas highlight in black the same three regions, one inside the MIRI FoV and two outside, where groups of sources show a common feature due to CO ice absorption}
\label{CCD_CO} 
\end{figure*}

In the left panel of Fig.~\ref{CCD_CO}, we show the $\text{[F444W]-[F466N]}$ versus $\text{[F150W]-[F200W]}$ color-color diagram (CCD) to trace the effect of CO ice as a function of extinction. In this CCD, we plot only sources with a photometric error in $\text{[F444W]-[F466N]} < 0.1~\text{mag}$, and we color the sources according to this error. The reddening vector, shown in red, was computed using the specific extinction law obtained by \citet{Daminelli} for the direction of Wd1. In Appendix \ref{Appendice_C} we compare the difference between this extinction law and  the \citet{WC24} extinction law.

As shown by \citet{Ginsburg_2023,gramze2025mappingicestarformingfilament,2026OJAp....963469G}, the presence of CO ice affects the $\text{[F444W]-[F466N]}$ color, causing sources to deviate from the direction of the reddening vector. As extinction increases, these sources no longer follow the reddening vector, but instead shift toward bluer $\text{[F444W]-[F466N]}$ colors.

To select sources showing photometric evidence of this absorption feature, we divided the sources into 0.2 mag wide bins of [F150W]-[F200W], from the color of the bluest source (0.29 mag) up to 4.0 mag, and computed the median [F444W]-[F466N] color in each bin (black squares in the left panel of Fig.~\ref{CCD_CO}). To identify the values of $x$ at which the slope of the median trend changes, we fitted the medians with a continuous segmented linear model with two break points
$$
Y(x)=c_0+c_1\,x+c_2\,\max(x-b_1,0)+c_3\,\max(x-b_2,0),
$$
where $Y$ is the median [F444W]-[F466N] color, $x=\mathrm{[F150W]-[F200W]}$, and $b_1<b_2$ are the break points. The function $\max(x-b_{1,2},0)$ returns the larger of $x-b_{1,2}$ and zero, which are zero for $x\le b_{1,2}$ and increases for $x>b_{1,2}$. Each of these terms therefore contributes to the model only beyond the corresponding break point, where it changes the slope of the fit; $c_1$ is the slope of the first segment, while $c_1+c_2$ and $c_1+c_2+c_3$ are the slopes of the second and third segments, respectively. We restricted the fit to the 16 bins containing at least five sources, weighted each median by its standard error, and determined the break points by $\chi^2$ minimization. The fit gives $b_1=1.30$ mag and $b_2=2.12$ mag (blue dotted vertical lines in Fig.~\ref{CCD_CO}), and slopes of +0.04, -0.05, and -0.27 for the three segments, respectively.

The first segment ($x<b_1$) has a positive slope ($+0.04$), comparable to that of the reddening vector ($+0.02$). Beyond $b_1$, the medians no longer follow the reddening vector and decrease slowly ($-0.05$). Beyond $b_2$ the slope is negative (-0.27) and the fit point along negative [F444W]-[F466N] color which is the signature expected for a flux absorption in F466N. We therefore adopt $b_2=2.12$ mag as the lower limit in [F150W]-[F200W] for the selection of CO ice candidates.

To establish the [F444W]-[F466N] color below which a source shows photometric evidence of CO ice absorption, we compared the observed colors with those expected for an ice-free star affected by the same extinction. We derived the expected color from the 3 Gyr PARSEC isochrone \citep{Bressan_2012}, considering the main sequence, subgiant, and red giant branches for masses $\geq1\,M_\odot$ (shown in orange in Fig.~\ref{CCD_CO}, reddened by $A_V=30$ mag). Among all the points of the isochrone, we adopted as reference the one with the bluest [F444W]-[F466N] color, so that any reddened point of the isochrone lies above the corresponding reddening line. The reference color, shown as a dashed violet line, is
$$
C_{\rm ref}(x)=-0.10+0.02\,(x-0.40).
$$
The selection does not depend on the age adopted for the isochrone, we tested PARSEC isochrones at 1 and 2 Gyr, and the difference in $C_{ref}$ is less than 0.01 mag.
We then selected as CO ice candidates the sources with $x>b_2$ which satisfy
 $$
 C_{\rm obs}+\sigma_{444,466}<C_{\rm ref}(x)- 0.1,
 $$
where $C_{\rm obs}=\mathrm{[F444W]-[F466N]}$ is the observed color of each source, $\sigma_{444,466}$ is its photometric error, and $0.1$ mag corresponds to  variation in magnitude due to CO gas absorption in the [F466N] \citep{2026OJAp....963469G}.
The selected sources (N=76) become progressively redder in [F150W]-[F200W], while becoming bluer in [F444W]-[F466N]. This behavior is consistent with additional attenuation of the F466N flux produced by CO ice absorption along the line of sight. We therefore interpret these sources as providing photometric evidence of CO ice absorption in the ISM along the line of sight in front of them. 
As reported in \mbox{\citet{2026OJAp....963469G}}, the absorption affecting the F466N band is primarily dominated by the CO ice feature at $4.675\,\mu\mathrm{m}$. A weaker contribution may also arise from the broad H$_2$O ice opacity extending into this wavelength range, while an OCN$^{-}$ feature may provide an additional contribution near the blue edge of the filter. The [F444W]-[F466N] color may also be affected by CO$_2$ ice absorption, since its strong feature at $4.27\,\mu\mathrm{m}$ falls within F444W but outside F466N. CO$_2$ absorption would increase the [F444W] magnitude and therefore shift [F444W]-[F466N] toward redder values, acting in the opposite direction to the blueward shift produced by CO ice absorption in F466N and potentially partially masking its effect in Fig.~\ref{CCD_CO}. By examining the [F444W]-[F405N] and [F405N]-[F466N] color combinations, we do not detect a significant additional photometric signature attributable to CO$_2$ ice.
Another effect that may influence the [F444W]-[F466N] color is photospheric molecular absorption in cool stars. In particular, photospheric CO absorption at $\sim 4.6\,\mu\mathrm{m}$ is observed in cool giant stars \citep{Cohen1992, Heras2002} and can reduce the F466N flux, making [F444W]- [F466N] more negative and therefore mimicking the effect of interstellar CO ice. However, \mbox{\citet{2026OJAp....963469G}} show that variations among stellar atmosphere models with $T_{\mathrm{eff}} \gtrsim 4000\,\mathrm{K}$ affect these filters by less than approximately $0.1$ mag, smaller than the color excess observed in our case. Although a photospheric contribution from cool stars cannot be excluded, the spatial association of the selected sources with the regions of highest extinction supports the interpretation that their blueward displacement is mainly related to absorption by foreground ISM rather than to a purely photospheric feature. Nevertheless, without spectroscopic observations we are not able to define the individual contributions to the observed absorption features. We also investigated a potential contribution from the $3\,\mu\text{m}$ $\text{H}_2\text{O}$ ice absorption feature within the F277W band by examining the $\text{[F200W]} - \text{[F277W]}$ color combination. However, no significant effects are detected.
The CCD also contains sources with $0.5\,\mathrm{mag}\lesssim\mathrm{[F150W]-[F200W]}\lesssim 1.5\,\mathrm{mag}$ and negative [F444W]-[F466N] colors. These colors are consistent with the predictions of the 3~Gyr isochrone of \citet{Baraffe} for objects with masses below $1\,M_\odot$, in the lowest-mass tail of the isochrone, rather than with CO ice absorption. Conversely, our CO ice candidates cannot be interpreted as this type of sources, since, at the high extinctions that characterize the selected sources, such low-mass objects would be too faint to be detected.\\
\indent
In the right panel of Fig. \ref{CCD_CO} we plot the spatial distribution of the sources from the left panel. The sources indicated as dots and color-coded by their error in the $\text{[F444W]-[F466N]}$ are the most extinguished sources in the left panel; consequently, their spatial distribution reveals that they are concentrated in the same three regions marked with the black squares in Fig. \ref{RA-DEC}.
\subsection{ISM stratification along the line of sight}
\label{spatial_distribution_chapter}
\begin{figure*}[hbt!]
    \sidecaption
    \includegraphics[width=12cm]{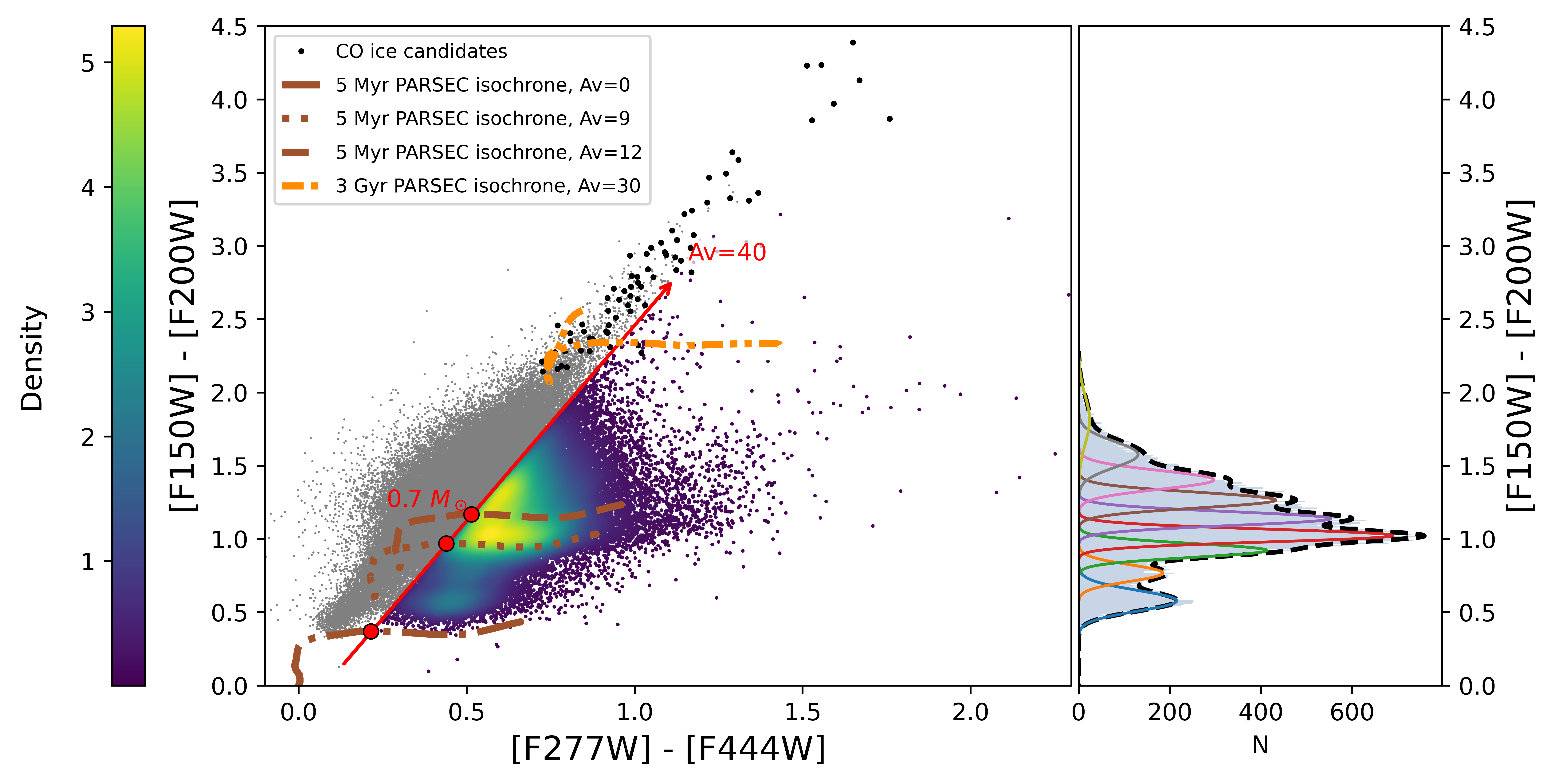}
    \caption{Left panel: $\text{[F277W]-[F444W]}$ vs. $\text{[F150W]-[F200W]}$ CCD. The red arrow indicates an extinction vector corresponding to $A_V = 40~\text{mag}$. Sources to the right of this vector are color-coded by density. The dark-orange lines represent the pre-main sequence branches of the 5~Myr PARSEC isochrones, plotted at $A_V = 0~\text{mag}$ (bottom), $A_V = 9~\text{mag}$ (middle), and $A_V = 12~\text{mag}$ (top). The orange line shows a 3~Gyr PARSEC isochrone at $A_V = 30~\text{mag}$, for which the pre-main sequence, main sequence, and giant branch phases are plotted. The red dots on the isochrones represent the position of a source with $0.7~M_\odot$. The sources marked in black are  the CO ice candidates selected in Fig. \ref{CCD_CO}. Right panel: Histogram showing the [F150W]-[F200W] color distribution for the sources selected in the left panel. The nine  Gaussian components obtained from the GMM and BIC analyses are shown as colored solid curves, while the black dashed line represents the sum of these components.}
    \label{CCD_POP}
\end{figure*}

In this section, we map the line-of-sight stratification of the ISM and locate the material where CO ice features were detected in Sect. \ref{CO_chapter}, with respect to Wd1. To this aim, we used the [F277W]-[F444W] versus [F150W]-[F200W] CCD shown in Fig.~\ref{CCD_POP} because it can provide the most effective separation between different stellar populations along the line of sight of the cluster. These stellar populations trace foreground sources, sources compatible with being cluster members, and background sources. In this CCD, we plot, as black dots, the sources that exhibit CO ice absorption features selected in Fig.~4.

To identify populations with similar $A_V$ and use them to trace the line of sight stratification of the ISM, we restricted the analysis to the region of the CCD where isochrones are nearly horizontal. We defined this region using the path of the $0.7\,M_{\odot}$ point of the 5~Myr PARSEC isochrone \citep{Bressan_2012} along the direction of the extinction vector, and considered only the sources located on the right side of this boundary.\footnote{We stress that the $0.7\,M_{\odot}$ value is adopted exclusively as a reference point to define the geometrical boundary in the CCD and does not represent a selection in stellar mass.}
For sources redder in [F277W]-[F444W] with respect to the $0.7\,M_{\odot}$ point, the direction of the extinction vector and the shape of the isochrone allow a single $A_V$ value to be assigned to each source. For sources bluer  with respect to the $0.7\,M_{\odot}$ point in [F277W]-[F444W] , instead, the isochrone bends toward a much steeper, nearly vertical sequence. In this part of the CCD, different combinations of stellar mass, evolutionary phases, and extinction can produce similar observed colors. Consequently, it is not possible to assign a unique value of $A_V$ to these sources.
Our conclusions are independent of the adopted isochrone, as older isochrones exhibit the same horizontal section; to show this, we compare a 3 Gyr and a 5 Myr PARSEC isochrone, both at $A_V=0~\text{mag}$, in Fig. \ref{CCD_ext_law}.

To separate different populations, we applied a Gaussian mixture model (GMM)\footnote{\url{https://scikit-learn.org/stable/modules/mixture.html}} to the  $\text{[F150W]-[F200W]}$ color distribution of our sample composed by 46572 sources (26\% of the sources in the CCD). The GMM statistically decomposes the observed distribution into a set of Gaussian components, each representing a distinct subpopulation.
To determine the optimal number of components, we used the Bayesian information criterion (BIC), which balances goodness of fit against model complexity by explicitly penalizing the number of free parameters in the model (and thus penalizes overfitting when increasing the number of Gaussian components). We computed the BIC for GMMs with different numbers of components and adopted the model that minimizes the BIC. In our case, the BIC reaches its minimum for a model with nine Gaussian components, as shown in Appendix \ref{Appendix_D}. We excluded from the GMM modeling sources with $\text{[F150W]-[F200W]} > 2.3~\text{mag}$ because,  as they are few in number, they biased the model toward an overestimation of the number of Gaussian components. To be more restrictive in the selection of sources belonging to each population identified by the GMM, we selected sources within $\pm 1\sigma$ of the mean of the corresponding Gaussian component. This selection criterion guarantees that each source belongs to a single Gaussian component, as there is no overlap within the selected intervals. For the first population, however, we did not impose a lower cut because all sources below the $-1\sigma$ threshold necessarily belong to this first foreground population.
To investigate the 3D spatial distribution of the ISM, we analyzed the distribution of the sources belonging to each population within the FoV (Fig. \ref{RA-DEC_9_P}), overplotted on a Herschel/PACS image at $160~\mu\text{m}$ 
(\citealp{Poglitsch,Molinari2010}), which highlights the structures of the cold ISM in the FoV. In these plots, red contours delimit the central region where we do not conduct our analysis due to the lack of sources caused by the massive stars that populate the innermost region of the cluster. For each population, we derived an $A_V$ value by de-reddening the mean $\text{[F150W]-[F200W]}$ color along the extinction vector until it intersects the 5~Myr PARSEC isochrone at ${A_V=0}$ mag .
\subsubsection{Analysis of the line-of-sight distribution of the foreground populations}
The foreground environment is tested by the first two Gaussian components, which trace a nearby, uniformly extinguished population across the field followed by a more distant foreground population affected by inhomogeneous absorption.
The first population, shown in panel (a) of Fig. \ref{RA-DEC_9_P}, with a mean $A_V = 3~\text{mag}$ is the closest foreground population. Its spatial distribution is uniform across the FoV. This population is predicted by the Besançon model of Galactic stellar population synthesis\footnote{\url{https://model.obs-besancon.fr/}} \citep{Czekaj_2014}, which forecasts the presence of a stellar population closer than 3~kpc, followed by a high increase in extinction, a trend consistent with our observations.
This behavior was also reported by \citet{Negueruela_2022}, who used Gaia EDR3 to identify a significant rise in extinction at $\sim$2.8~kpc due to the Scutum-Centaurus arm.

The second foreground population with a mean extinction $A_V=6$ mag is shown in panel (b) of Fig. \ref{RA-DEC_9_P}, exhibits an inhomogeneity in the spatial distribution, with 72\% of the sources located in the western half and 28\% in the eastern half. This inhomogeneity suggests the presence of a gradient in the $A_V$ with an increase of extinction in the eastern part of the FoV  due to intervening material behind the first population. 
This behavior is also  observed in Fig. \ref{RA-DEC} and noted in previous studies by \citet{Gennaro} and \citet{Daminelli}.
\subsubsection{Analysis of the line-of-sight distribution of the cluster populations}
Most cluster members are contained in the population shown in  panel (c) ($A_V = 9~\text{mag}$), panel (d) ($A_V = 10~\text{mag}$), and panel (e) ($A_V = 12~\text{mag}$) of Fig. \ref{RA-DEC_9_P}. Observing the spatial distribution of these three populations, it appears evident that the sources in panel (c) are more concentrated in the southwestern part of the FoV, implying that the west-east extinction trend is still present even in this population. The sources in panel (d) are more concentrated in the central part of the FoV, as expected for cluster members. In fact, the stellar density within the 2-arcmin blue circle, which encompasses the saturated core marked by the red contour, drops from $\sim 300~\text{stars/arcmin}^{2}$ to $\sim 130~\text{stars/arcmin}^{2}$ in the outer regions of the FoV.\\
\indent
Comparing the spatial distribution of these three populations, we are able to map the extinction variations within the cluster, which are linked to some bright structures visible in the $160~\mu\text{m}$ Herschel image shown in Fig. \ref{RA-DEC_9_P}, such as the elongated arch-like structure, highlighted by orange contour, in the upper part of the FoV. This arch-like structure was identified as one of the high-extinction structures observed in Fig. \ref{RA-DEC} highlighted by continuous green contour. Since it is not traced by the foreground populations, it is likely located within the cluster or slightly in front of it. Its arch-like morphology may therefore indicate either an origin related to the cluster's massive stars or a structure shaped by their feedback. This positioning with respect to Wd1 is supported by \citet{Sano_2026} through ASTE $^{12}\text{CO}(J=3-2)$ submillimeter observations. In their work, they found a molecular cavity with a radius of 3.4~$\text{pc}$ wrapped around Wd1, which is composed of an arch-like structure in the same position  and dimensions as ours. They collocate this structure in the Wd1 environment and attribute its origin to a wind-blown bubble driven by the cluster's massive stars. This independently confirms our analysis regarding both the placement of this structure and its origin resulting from stellar feedback. In panel (e), a decline in the number of sources is observed in the southern part of the FoV, corresponding with a bright nebular structure visible in the Herschel image. This region is more populated in panel (d), suggesting that this population is not affected by the presence of the ISM in this specific part of the FoV and implying that this material is located in the environment of the cluster specifically in its outermost part.
\subsubsection{Analysis of the line-of-sight distribution of the background populations}
\begin{figure*}[t!]
   \centering
    
    \includegraphics[width=0.32\textwidth]{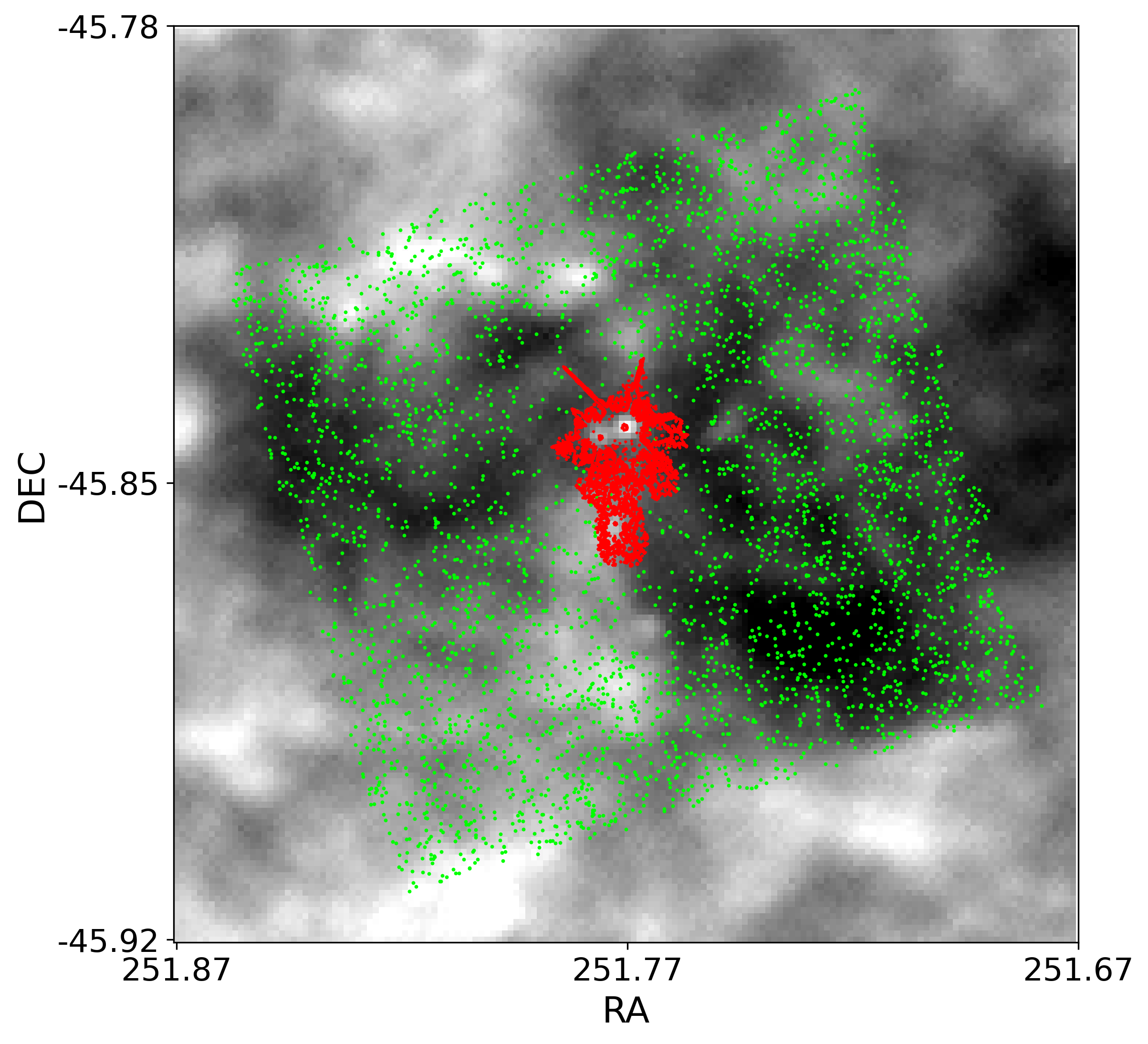}\panellabel{a}\hfill
    \includegraphics[width=0.32\textwidth]{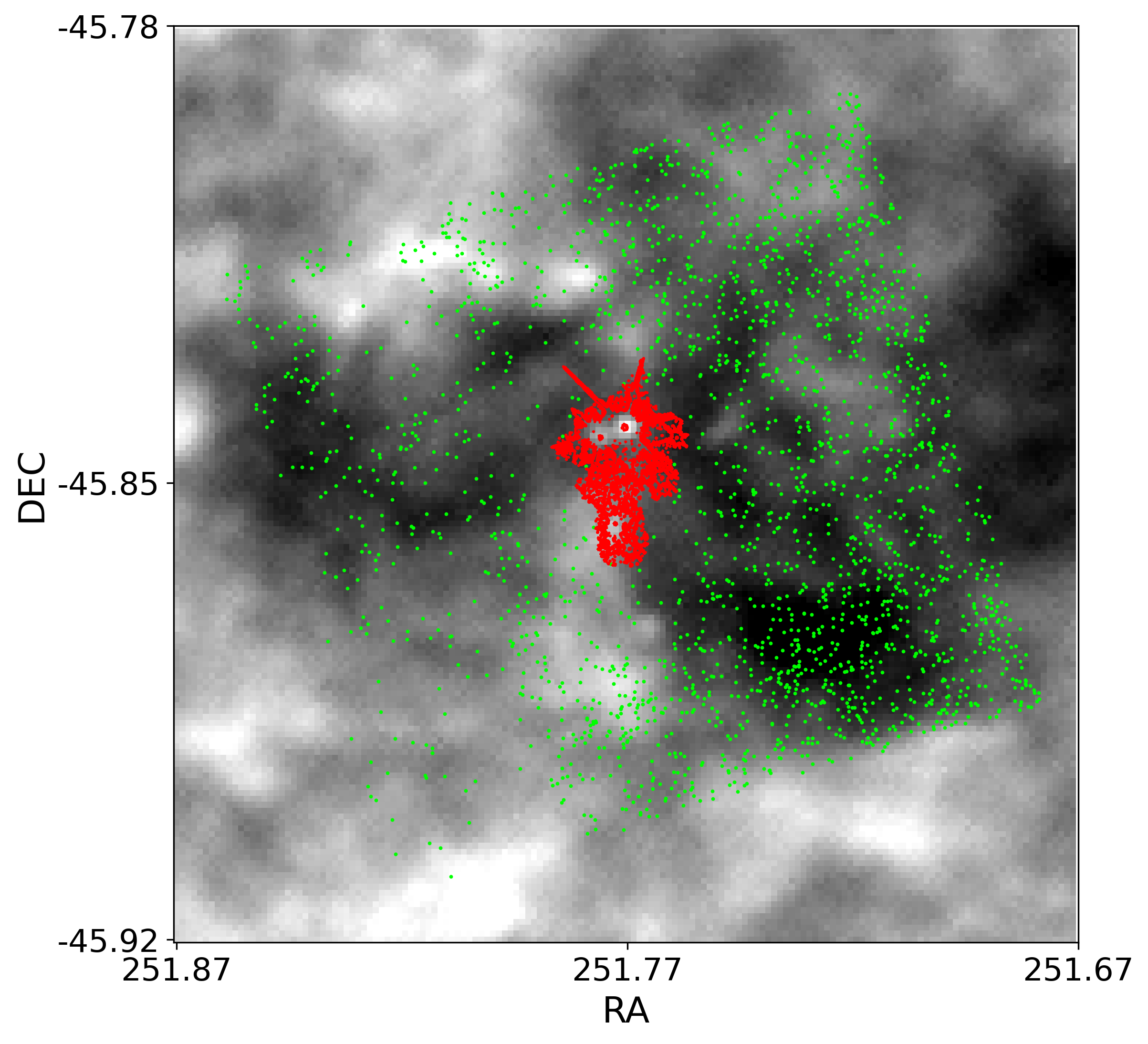}\panellabel{b}\hfill
    \includegraphics[width=0.32\textwidth]{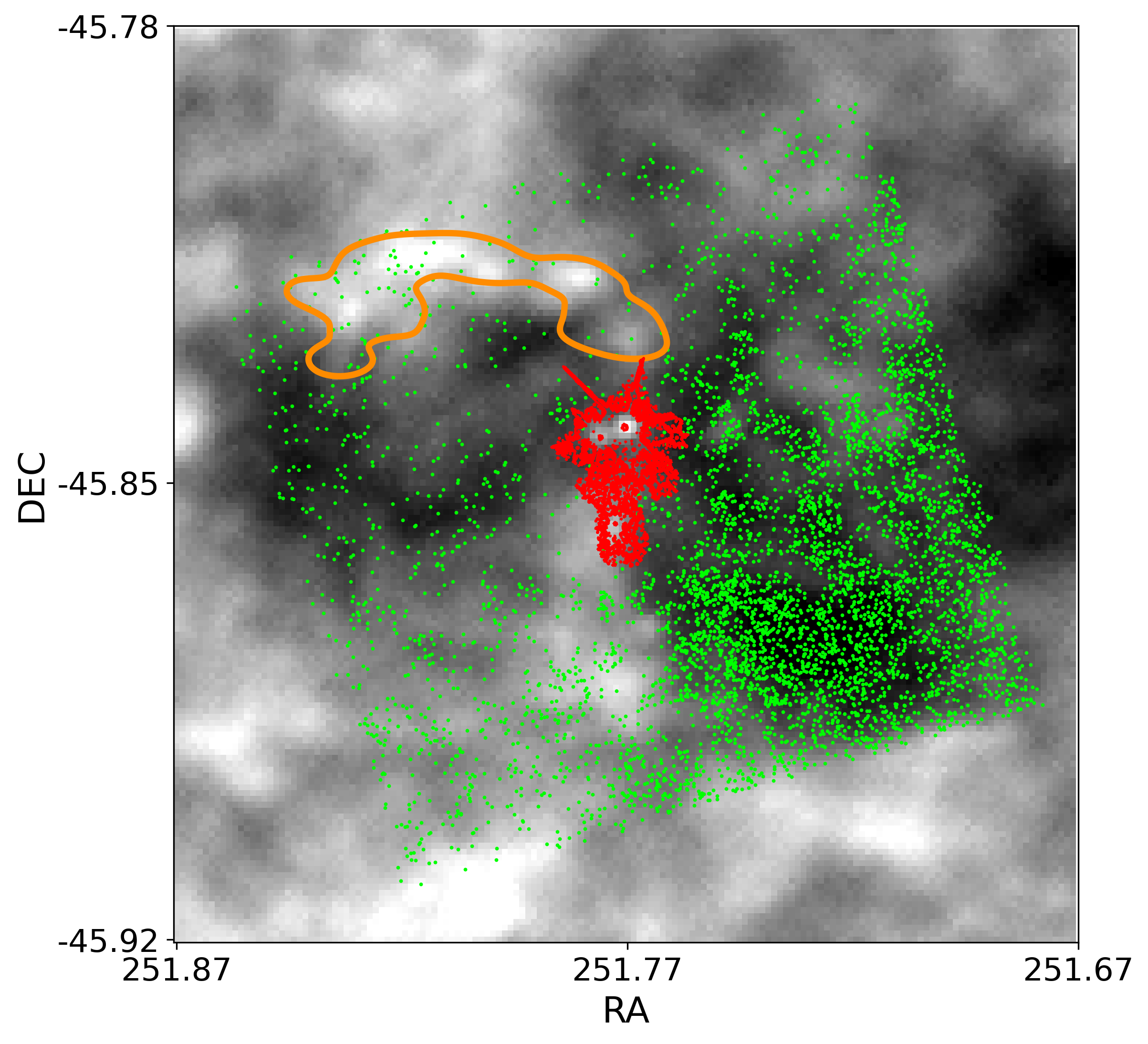}\panellabel{c}\\[2mm]
    \includegraphics[width=0.32\textwidth]{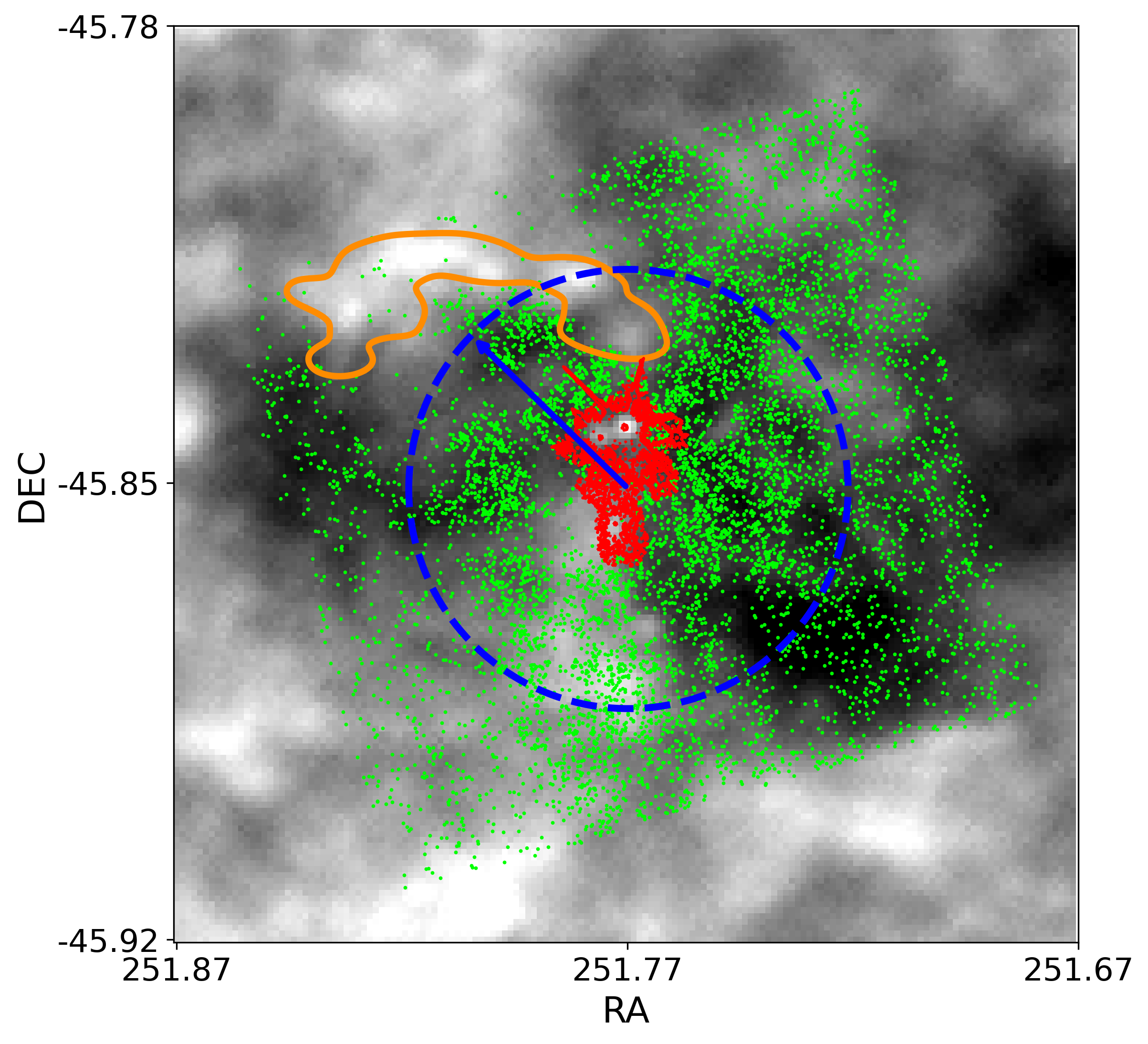}\panellabel{d}\hfill
    \includegraphics[width=0.32\textwidth]{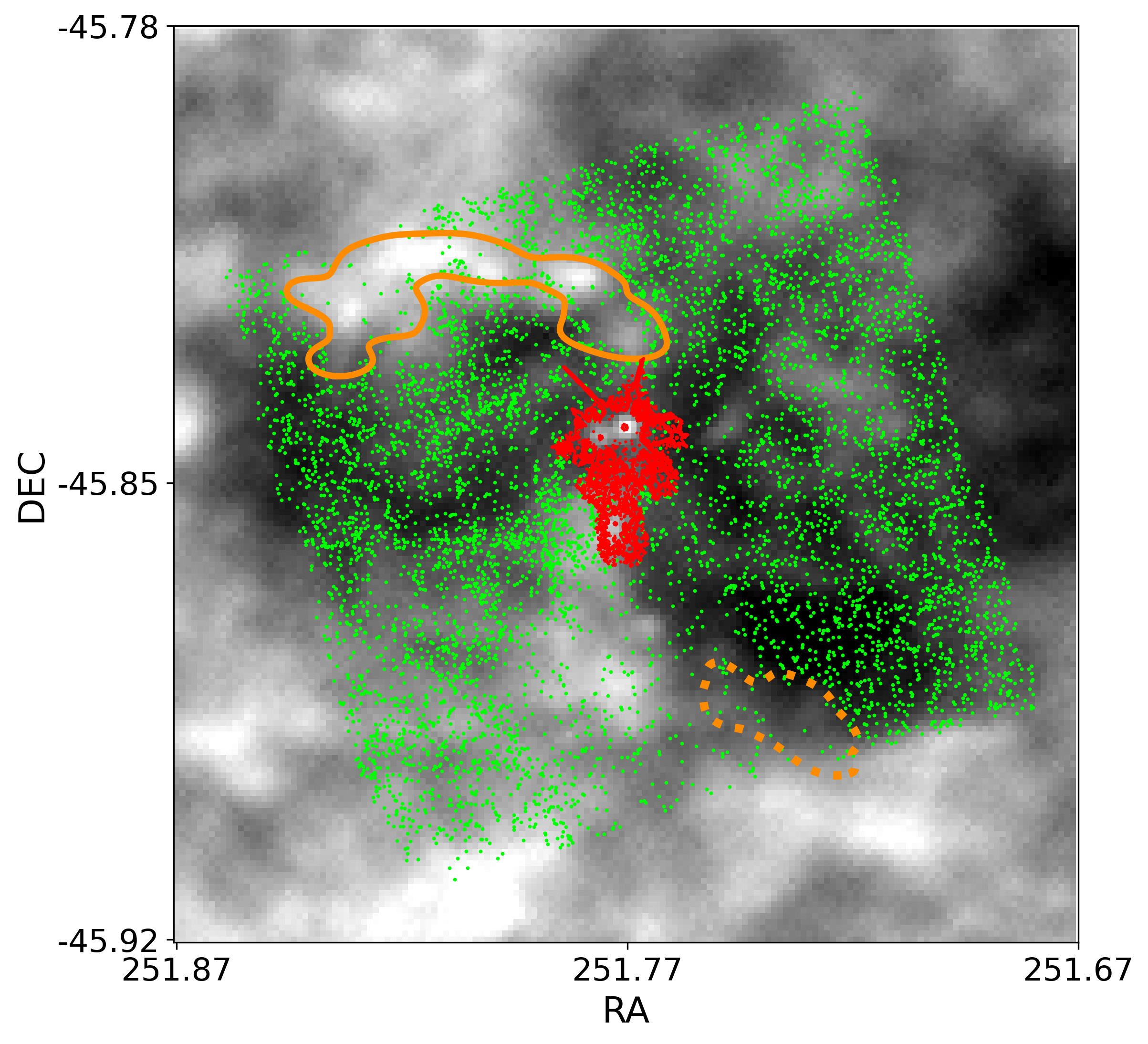}\panellabel{e}\hfill
    \includegraphics[width=0.32\textwidth]{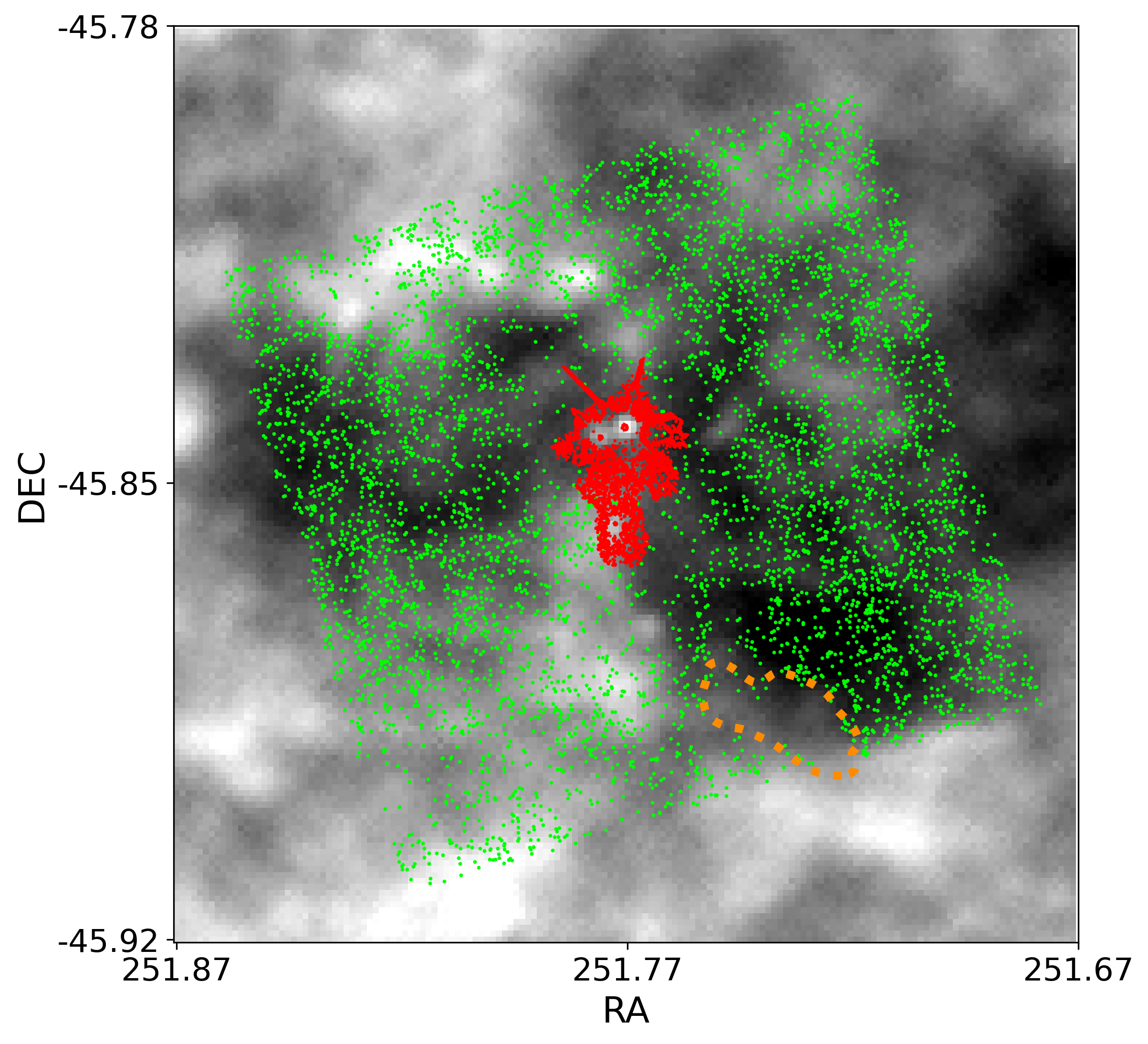}\panellabel{f}\\[2mm]
    \includegraphics[width=0.32\textwidth]{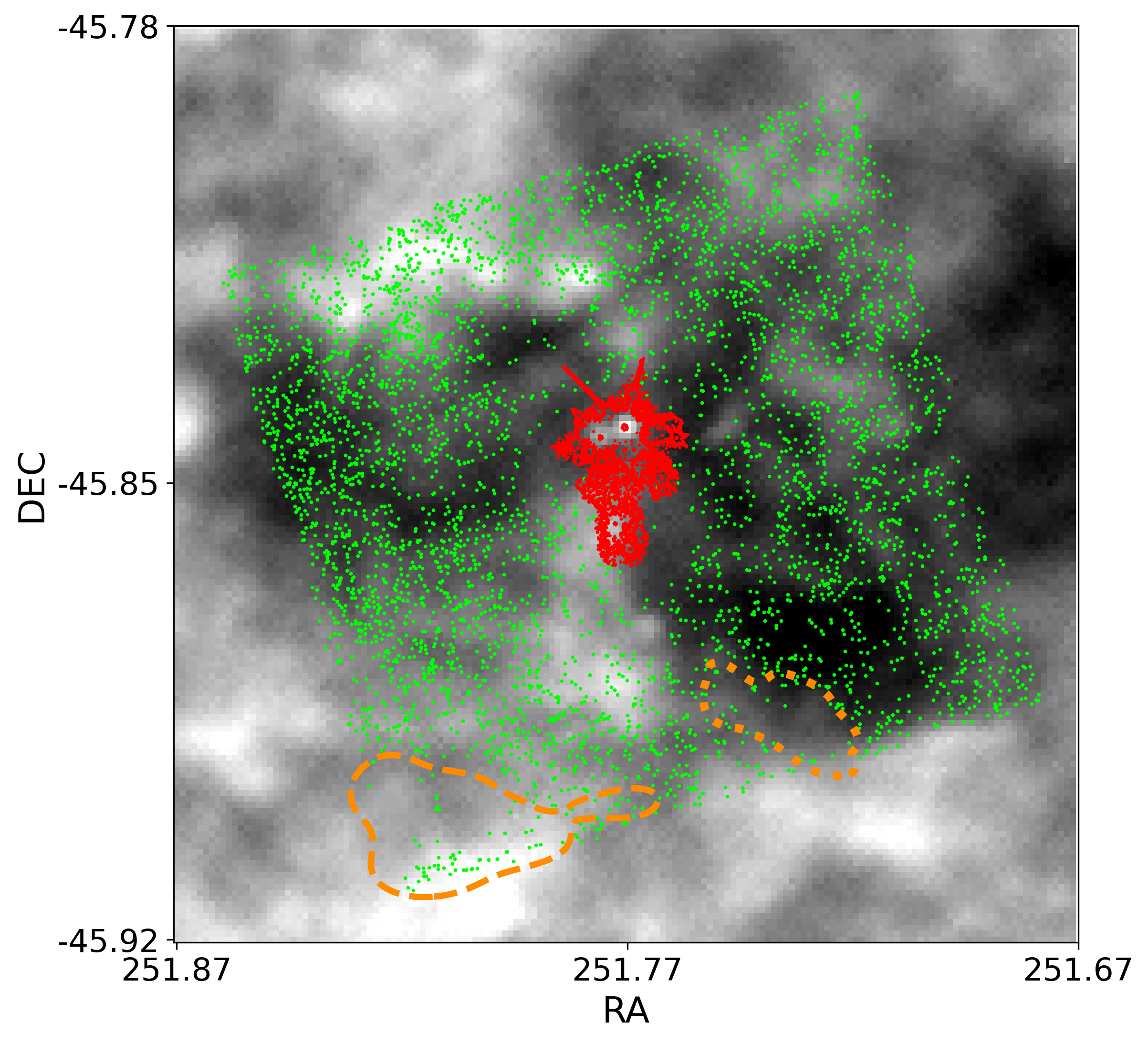}\panellabel{g}\hfill
    \includegraphics[width=0.32\textwidth]{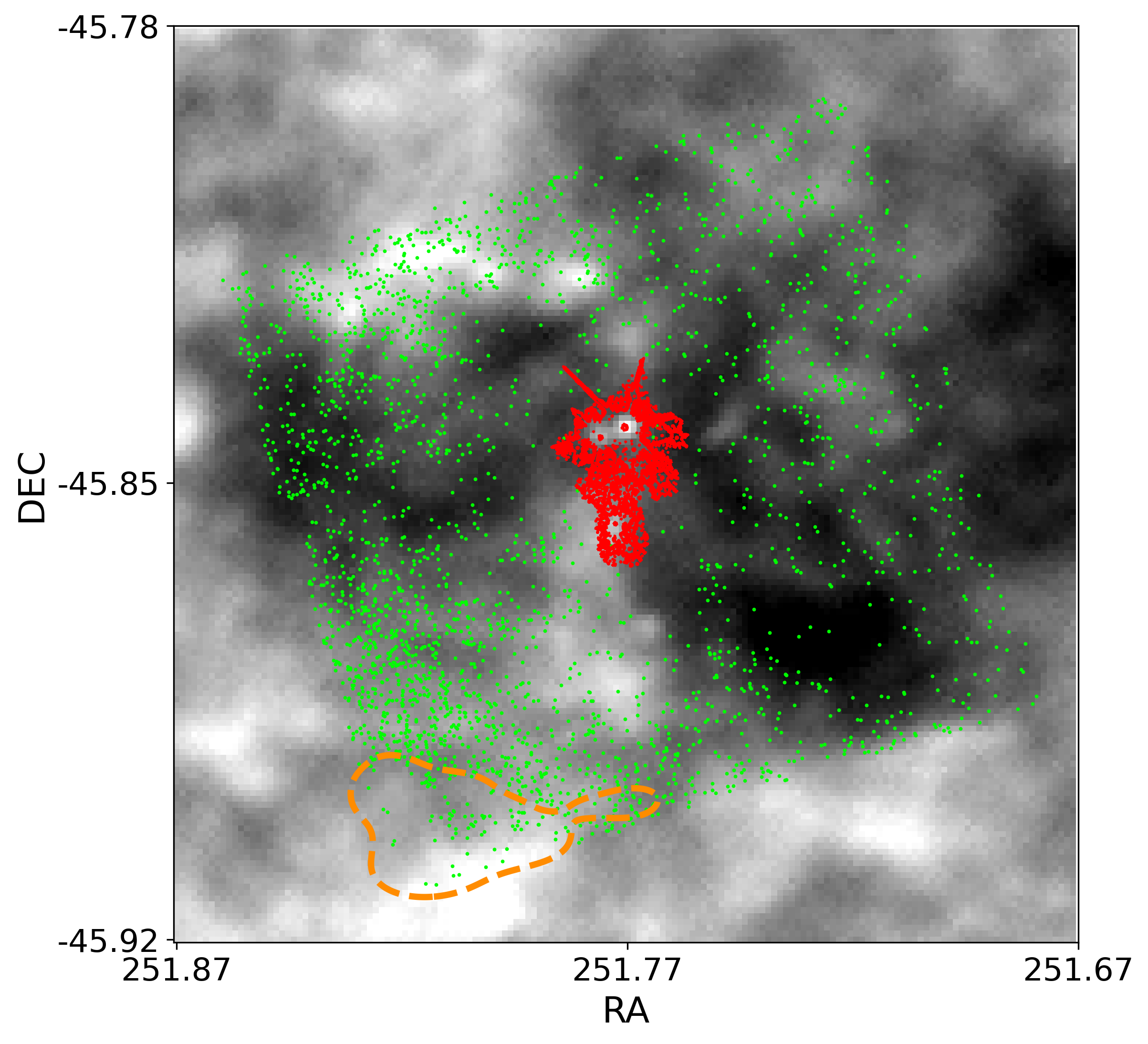}\panellabel{h}\hfill
    \includegraphics[width=0.32\textwidth]{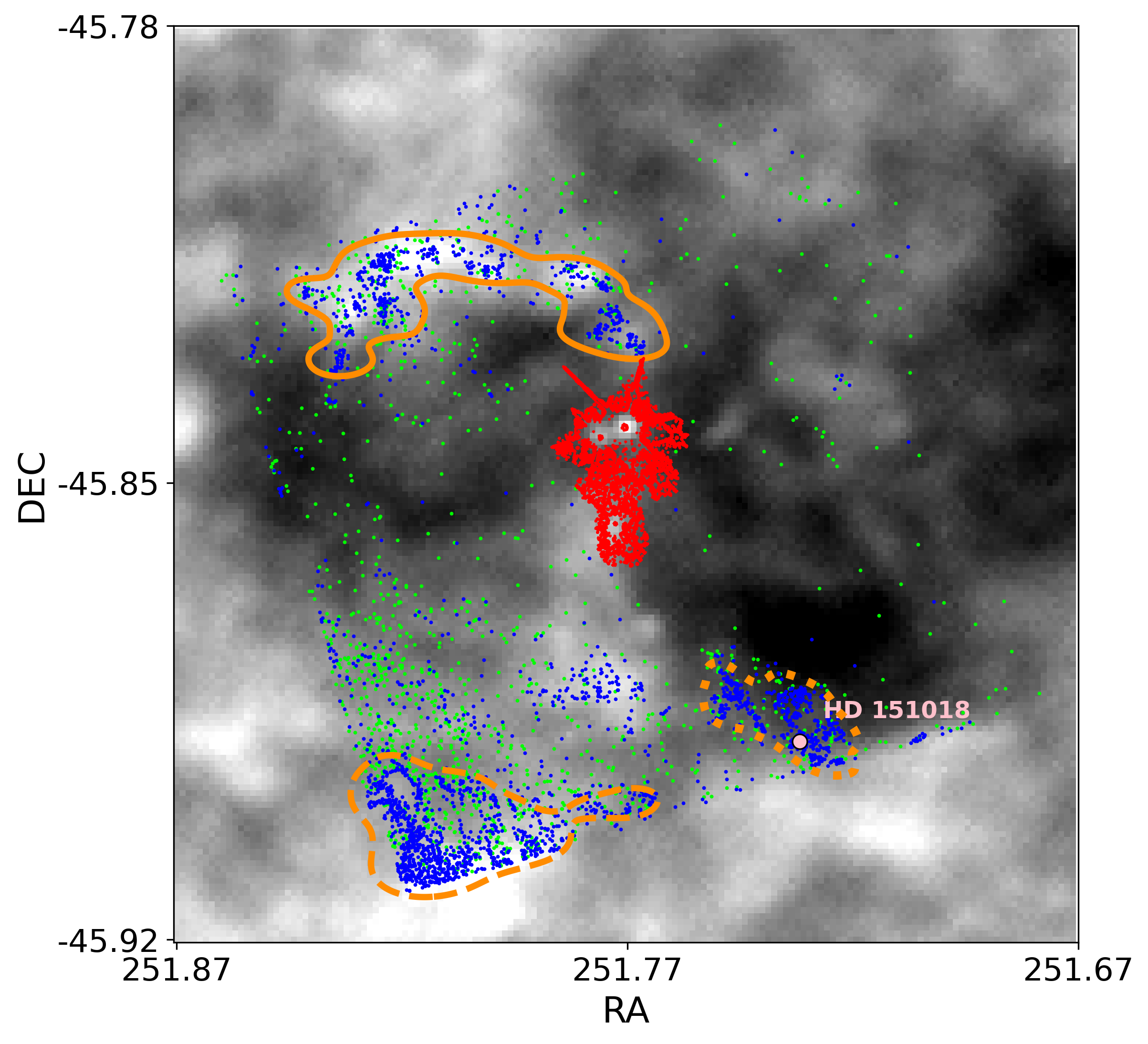}\panellabel{i}
    \caption{Spatial distribution of sources for the different populations defined in Fig. \ref{CCD_POP}, overlaid on a Herschel 160\,$\mu$m image. We plot only sources within $\pm1\sigma$  for each Gaussian component. For each panel, we report the number of sources, the mean $A_V$ value obtained by de-reddening the sources with respect to a 5\,Myr isochrone at $A_V=0$, and the [F150W]-[F200W] color interval of the population. Panel a: 3841 sources, $A_V=3$~mag, $\text{[F150W]-[F200W]}$ from 0 to 0.65~mag. Panel b: 2356 sources, $A_V=6$~mag, $\text{[F150W]-[F200W]}$ from 0.71 to 0.82~mag. Panel c: 4923 sources, $A_V=9$~mag, $\text{[F150W]-[F200W]}$ from 0.87 to 0.97~mag. Panel d: 6984 sources, $A_V=10$~mag, $\text{[F150W]-[F200W]}$ from 0.98 to 1.07~mag. Panel e: 6074 sources, $A_V=12$~mag, $\text{[F150W]-[F200W]}$ from 1.09 to 1.19~mag. Panel f: 5537 sources, $A_V=14$~mag, $\text{[F150W]-[F200W]}$ from 1.21 to 1.32~mag. Panel g: 4639 sources, $A_V=15$~mag, $\text{[F150W]-[F200W]}$ from 1.34 to 1.47~mag. Panel h: 3020 sources, $A_V=17$~mag, $\text{[F150W]-[F200W]}$ from 1.49 to 1.65~mag. Panel i: 5173 sources, $A_V=20$~mag, $\text{[F150W]-[F200W]}$ from 1.66 to 1.98~mag in green, and $\text{[F150W]-[F200W]} > 1.98$~mag in blue. The red contour in the central part of the image delimits the area that we do not investigate, owing to a lack of sources. The orange contours delimit the regions at high extinction. In panel (a), we display all the sources with a value of $[F150W]-[F200W]<1\sigma$ of the first Gaussian component. Panel (d) shows a blue circle with a radius of $2\arcmin$ (indicated by the blue arrow). In panel (i), since these are background sources, all stars with $[F150W]-[F200W] > 1.98$\,mag are also included (blue dots). The pink dot shows the position of the foreground star HD 151018.}
    \label{RA-DEC_9_P}
\end{figure*}

Populations shown in panel (f) ($A_V = 14~\text{mag}$) and (g) ($A_V = 15~\text{mag}$) of Fig. \ref{RA-DEC_9_P} trace the environment immediately behind the cluster. They are spatially uniformly distributed except for the bottom regions highlighted by orange contours, indicating that the higher extinction observed in these two populations is due to the presence of ISM located behind the cluster, which selectively obscures only the background populations while leaving the cluster and foreground populations unaffected. In contrast to the cluster populations, the arch-like structure is populated, suggesting that at least some of the sources along this structure may correspond to sources not detected in panels (c), (d), and (e) but shifted to higher extinction. This allows us to estimate that this structure produces an additional extinction of at least $A_V = 4~\text{mag}$, or even slightly more since the small number of stars associated with the population (c) in this part of the field does not allow us to better constrain the contribution to the extinction of the arch.

The spatial distribution of sources in panel (h) (mean $A_V = 17~\text{mag}$) reproduces the trend observed in Fig. \ref{RA-DEC}, where high-extinction sources are more numerous (70\%) in the eastern part of the FoV. This behavior is opposite to the distribution of the sources in panels (b) and (c), where lower-extinction sources are predominantly located in the western part of the FoV and are comparatively sparse in the eastern region.

Panel (i) represents the spatial distribution of the most extinguished sources. We plot in green the sources of the most extinguished population, with a mean $A_V = 20~\text{mag}$, and in blue all the sources with $\text{[F150W]-[F200W]} > 1.98~\text{mag}$ selected from the CCD shown in Fig. \ref{CCD_POP}. This group also includes  CO ice candidates, which are among the most reddened sources in the entire catalog. Based on their position relative to the 3~Gyr PARSEC isochrone plotted in Fig. \ref{CCD_POP}, they are consistent with background giant stars, as they approximately follow the giant branch of that isochrone. The eastern region highlighted by dashed lines, which begins to appear unpopulated in panel (g), is populated in this panel. This indicates that the ISM in this area causes an increase in extinction for these sources by a factor of $A_V \geq 5$.

As discussed in Sect.~\ref{Extinction map chapter} we have observed three specific high extinction regions where the sources show photometric CO ice absorption features. The first one is the arch, which likely lies in the proximity of the cluster. This structure cannot be located in the foreground of the cluster, as it is not visible in the two foreground populations, and starts to be visible in the third population ($A_V = 9~\text{mag}$), which is associated with the less extinguished area of the cluster, or its immediate foreground. The fact that this structure is populated by sources in panels (f) and (g) suggests that it cannot be located in the background. In detail, the entire arch, and in particular its final part where CO ice is observed, increases the extinction of the sources from values compatible with the cluster ($9~\text{mag} < A_V < 12~\text{mag}$) to $A_V > 20~\text{mag}$.

The second structure is located in the southwestern part of the NIRCam FoV  delimited by the dotted contour. It appears visually close to the foreground O9~Ib star HD~151018 \citep{Sota_2014}, which is marked in pink in panel (i) and located at a distance of $2.17$~kpc \citep{2020yCat.1350....0G}. The material responsible for the extinction increase in this area is likely unrelated to the presence of this star; given its distance, spatial inhomogeneities in the source distribution would already be expected in population (a). Instead, the extinction effect due to the ISM in this zone begins to appear in panel (e) and becomes more evident in panels (f) and (g), where we observe a lack of sources. This implies that this obscuring ISM is located either within the outermost part of Wd1 or in its immediate background. 

The third one, delimited by the dashed contour, is located in the southeast corner of the field. The deficit in the number of observable sources in this area begins to manifest in panel (g), placing this ISM component in the cluster background.
\subsection{Insights from mid-infrared images} 
\label{MIRI_observations}
We complete our analysis using JWST/MIRI \citep{2015PASP..127..686G,Wright_2023} observations presented in \citet{guarcello2024ewocsiiijwstobservationssupermassive}. 
As shown in the right panel of Fig. \ref{CCD_CO}, the JWST/MIRI observations cover only one of the three high-extinction structures observed in Fig. \ref{RA-DEC} and also observed in panel (i) in Fig. \ref{RA-DEC_9_P} and where we observe photometric CO ice absorption features.

In Fig. \ref{MIRI}, we show two different zoomed portions of the MIRI image at $7.7~\mu\text{m}$, corresponding to the top region highlighted by a black square in Fig. \ref{RA-DEC}. This observation reveals a dark cloud that stands out against the diffuse emission background observed at this wavelength, which is dominated by emission from polycyclic aromatic hydrocarbons (PAHs), whose strong vibrational bands peak around $7.7~\mu\text{m}$ \citep{Perault_1996,Carey_1998,Tielens}. These molecules are excited by UV photons and reemit in the mid-infrared, producing a bright Galactic background whereby clouds with high column densities can appear in absorption.
This dark structure spatially overlaps sources that show absorption from CO ice. It has dimensions of $\sim 17\arcsec \times 2\arcsec$, which correspond to 0.33 × 0.04 pc and an area of $1.3 \times 10^{-2}~\text{pc}^2$ ($1.2 \times 10^{35}~\text{cm}^2$) at the cluster distance of $4.23~\text{kpc}$.

This specific region reveals a clear spatial overlap between the dark cloud and a single droplet, a structure produced by the interaction between massive stellar winds and the cluster environment \citep{Larkin}, which is indicated by a blue arrow in both panels of Fig.~\ref{MIRI}. The origin of this droplet indicate that it must be in the cluster  or in its surrounding. Consequently, we can infer that the dark cloud is not located in the foreground. On the other hand, the lack of cluster-associated stars in this same area, discussed in Sect.~\ref{spatial_distribution_chapter}, suggests that it is not a background structure either. To better constrain the location of the cloud within the Wd1 environment, we examined it in the F187N and F405N narrowband images (presented in Appendix~\ref{Appendice_A}), which trace the $\text{Pa}\alpha$ and $\text{Br}\alpha$ hydrogen emission lines. No detectable features are found in either of these transitions along the shape of the cloud. Since these lines typically arise from the recombination of hydrogen gas ionized by the intense UV radiation field of massive stars (such as OB or WR types), the lack of detectable flux along the cloud profile implies that this region is either oriented toward us while being shielded from UV photons, or lies at a sufficiently large physical distance from the radiation field produced by the Wd1 massive stars.

Two groups of sources are plotted in the right panel of Fig. \ref{MIRI}. The first group, shown as dots, are sources with counterparts in the F150W, F200W, F277W, and F444W filters that exhibit CO ice absorption features, color-coded according to their $A_V$ computed by projecting these sources onto a 3~Gyr, $A_V = 0~\text{mag}$ isochrone in Fig. \ref{CCD_POP}, for which the pre-main sequence, main sequence, and giant branch are plotted. 

Given the position of these sources in the CCD (left panel of Fig. \ref{CCD_POP}), the exact $A_V$ values remain uncertain within approximately $\pm5$~mag. This uncertainty is due to an intrinsic geometric degeneracy along the 3~Gyr isochrone; owing to the different slopes of its evolutionary phases, a source can be described either as a less extinguished main-sequence star or as a more extinguished post-main-sequence star, making it  difficult to determine a unique value of $A_V$.

The second group, shown as triangles, are the sources selected in the horizontal part of the isochrone in the CCD in Fig. \ref{CCD_POP} for which we calculated $A_V$ using the procedure explained in Sect. \ref{spatial_distribution_chapter}. 
In this image we observe that sources with CO ice absorption are located over the areas on the dark cloud or closely around it, and present significantly higher extinction than other sources located further away from it.
\section{Discussion}
\label{idrogen_column}
\subsection{Estimation of the mass of the dark cloud}
\begin{figure*}[hbt!]
    \centering
    \includegraphics[width=1\textwidth]{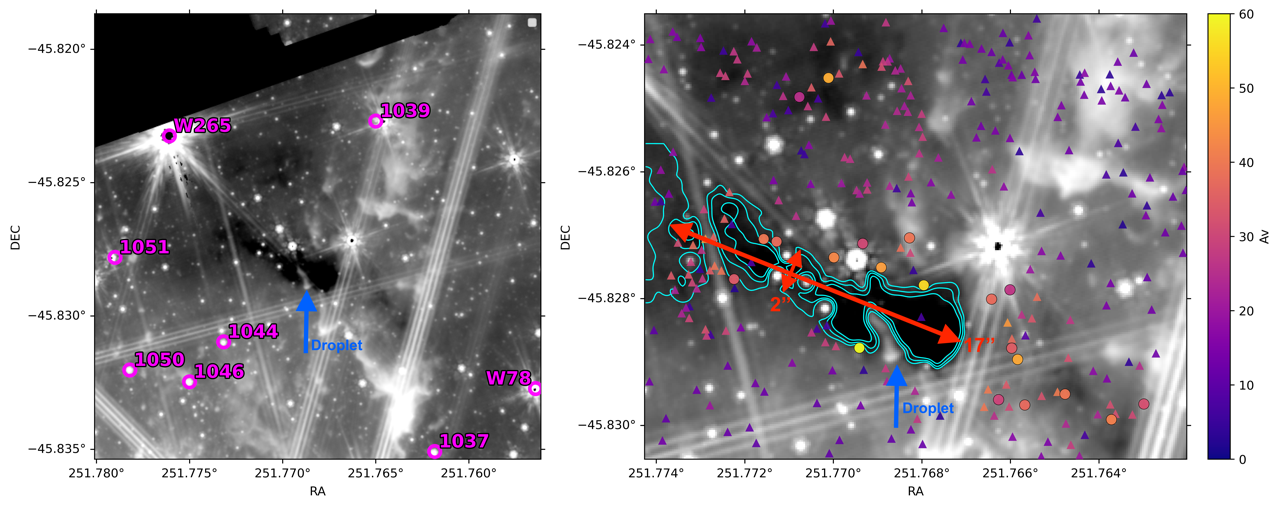}
    \caption{JWST/MIRI zoomed images at $7.7~\mu\text{m}$ of the region where the dark cloud is visible, corresponding to the top region highlighted by the black square in Fig. \ref{RA-DEC}. In both panels, we highlighted with a blue arrow the droplet which we use to constrain the position of this dark cloud with respect to Wd1. Left Panel: Magenta dots are massive stars from \citet{2020A&A...635A.187C}. Right Panel: The sources in this panel are the sources selected in the CCD in Fig. \ref{CCD_POP}, color-coded by their $A_V$. Dots mark   photometric CO ice  candidates selected in Fig.~\ref{CCD_CO}; triangles mark the sources belonging to the nine populations. Red arrows indicate the angular dimensions of the dark structure, $17\arcsec \times 2\arcsec$, corresponding to physical dimensions of $0.33 \times 0.04~\text{pc}$ at 4.23 kpc. The cyan contours are built to indicate the shape of  the dark cloud.}  
    \protect\phantomsection
    \label{MIRI}
\end{figure*}

To investigate the nature of the dark cloud identified in the JWST/MIRI image in Fig. \ref{MIRI}, we estimated its hydrogen column density and mass from the extinction of the sources exhibiting CO ice absorption (dots in Fig. \ref{MIRI}). A portion of these sources are spatially associated with the dark cloud and show extinctions in the range $A_V \sim 30\text{--}60~\text{mag}$. Since in Sect. \ref{spatial_distribution_chapter} and Sect. \ref{MIRI_observations} we have restricted the position of this dark cloud to the proximity of Wd1, these values must include a foreground contribution along the line of sight of about $A_V \sim 9~\text{mag}$. We therefore subtracted this component and adopted an extinction range of $A_V \sim 20\text{--}50~\text{mag}$ for the structure itself. We converted $A_V$ into hydrogen column density using the empirical relation by \citet{G_ver_2009}
$$N(\text{H}) = (2.21 \pm 0.09) \times 10^{21} A_V~\text{cm}^{-2}.$$
The resulting column densities range from  $N(\text{H}) \sim 4.4 \times 10^{22}$ to $1.1 \times 10^{23}~\text{cm}^{-2}$, corresponding to a mass range of $\sim 5\text{--}11~M_{\odot}$ for the observed structure. 

To constrain the lifetime of this cloud, we estimated its free-fall timescale. As calculated by \citet{2012ApJ...744..190T}, the free-fall time for a filamentary structure is systematically longer than that of a spherical cloud; specifically, the filamentary timescale scales as the  spherical free-fall time multiplied by a geometric factor proportional to $\sqrt{A}$, where, in our case, $A=L/R\simeq8.25$ is the aspect ratio determined by the cloud's half-length $L$ and radius $R$. Accounting for this geometric correction due to the filamentary shape  results in a free-fall timescale of $\sim100~\text{kyr}$.
\subsection{Interpretation of the nature of the dark cloud}
We consider different possible origins on the nature of the dark cloud. A first possibility, considering the Wd1 environment, is that it is circumstellar material ejected by the nearby yellow supergiant W265 (visible in the left panel of Fig. \ref{MIRI}). This type of stars represents unstable, evolved, massive objects known to undergo strong, sometimes episodic mass loss and to produce dusty circumstellar ejecta \citep{deJager1998}. Given the estimated mass of the structure, the dark cloud is more plausibly interpreted not as the result of a single ejection event, but as the dense and cooled remnant of multiple mass-loss episodes. This scenario would be plausible if W265 is located in front of the cluster with the whole cloud blowing away from it; however, if this material had been ejected with enough momentum to move inward against the cluster wind, it would have been completely fragmented.

A second possibility is that the dark nebula is linked to the larger-scale structure of the arch. Under the influence of cluster feedback, the material composing this large-scale structure could be fragmenting into smaller substructures, forming this elongated and highly dense nebula where  we find photometric evidence of CO ice absorption features. Due to its estimated mass and spatial dimensions, such a fragmented dark structure is compatible with a Bok globule \citep{Bok}, a class of objects which generally exhibit sizes of $0.1 - 1$ pc and masses up to a few tens of solar masses \citep{Clemens1988, Bourke1995}. While isolated globules in quiet environments, such as Barnard 68 ($R \sim 0.06$ pc, $M \sim 2.1 \, M_\odot$), are in hydrostatic equilibrium \citep{Alves2001} and typically present a spherical geometry, the elongated aspect ratio of our dark cloud strongly indicates the structural shaping driven by stellar feedback from the cluster. Given the intense feedback characterizing the Wd1 environment, this fragmented feature can be interpreted as a small molecular cloud undergoing radiation-driven implosion (RDI). According to the physical mechanisms detailed by \citet{Bertoldi1989}, \citet{Lefloch1994} the exposure of a dense clump to the ionizing UV flux of nearby massive stars generates a converging shock that strongly compresses the structure laterally. This interaction accounts for both the nature and the highly asymmetric shape of such clouds, reshaping them into cometary globules characterized by a dense, shielded head and an elongated downstream tail. This substantial geometric compression naturally induces a steep internal density gradient, as evidenced by the fact that the sources showing CO ice features are located along the edge of this nebula, as well as a high extinction value. This interpretation is consistent with both the apparent location of the cloud close to the cluster and the presence of cold, dense material traced by the CO ice absorption.\\
Alternatively, a third hypothesis is that the structure represents a compact remnant of primordial material left over from the initial formation of Wd1. In this scenario, the dark feature would correspond to a small, dense, and well-shielded molecular clump that has managed to survive in the cluster environment until the present day. Its detection in absorption at 7.7 $\mu$m, along with the possible presence of CO ice, is highly characteristic of the dense cores found within infrared dark clouds (IRDCs), which are cold, dense molecular structures seen in absorption against the bright mid-infrared Galactic background \citep{2006ApJ...641..389R,Rathborne_2010}. However, in the environment of Wd1, where massive-star winds and supernova explosions are expected to have strongly swept the surrounding medium, the survival of such a primordial, compact, and shielded clump over several Myr would be particularly remarkable \citep{Zwart}.
\section{Summary and conclusions}
\label{conclusions}
We have presented JWST/NIRCam narrowband observations of Westerlund 1 obtained within the EWOCS survey. We used these data to characterize the interstellar medium along the line of sight toward the cluster, producing the most detailed extinction map in this direction and detecting  photometric evidence of CO ice absorption features related to clouds, one of which seems to lie close to the cluster.
\begin{itemize}
    \item 
    We constructed an extinction map from stellar colors using the [F150W]-[F200W] across the FoV. The map confirms a large scale extinction gradient increasing from the western to the eastern region of the field, with a gradient value of 0.05 mag/arcmin in this color. In particular, we identified a coherent structure called the arch in which the sources have $A_V>12$ mag, and three specific regions where the sources have values of $A_V>20$ mag. 
    \item We used the [F444W]-[F466N] color to trace the presence of CO ice absorption features. The three high extinction regions show evidence of this molecule in icy form, suggesting an environment cold enough to allow CO to condense onto dust grains.
    \item Using the CCD [F277W]-[F444W] versus [F150W]-[F200W], we reconstructed the 3D stratification of the interstellar medium in the direction of Westerlund 1. We applied a Gaussian mixture model, with the Bayesian information criterion, to decompose the [F150W]-[F200W] distribution into nine populations at increasing extinction.
\end{itemize}
The comparison among the different spatial distributions of the populations shows:
\begin{itemize}
    \item  the large-scale extinction gradient across the field is not present in the foreground population with mean $A_V=3$ mag, whose spatial distribution is consistent with a relatively uniform ISM. The gradient becomes visible starting from the second population characterized by a mean extinction of $A_V = 6$ mag, indicating that the ISM begins to become inhomogeneous between these two populations. Using simulations from the Besançon model of the Galaxy, together with previous studies, we place the increase in extinction between these two populations at a distance of $\simeq 2.8-3$ kpc.
    \item The sources compatible with candidate cluster members show a spread in extinction, ranging from $A_V = 9$ mag to $A_V = 12$ mag. The least extinguished candidate cluster-member population appears spatially inhomogeneous and shifted toward the western side of the FoV.
    
    \item We are able to locate the three regions showing CO ice absorption and the arch along the line of sight. The southwestern clump, close in projection to HD 151018, and the southeastern clump in the corner of JWST/NIRCam FoV are located in the background with respect to Westerlund 1. In contrast, the CO ice region associated with the arch is located in the  Westerlund 1 environment.
\end{itemize}
 Observing the MIRI images at 7.7$\,\mu$m, we identified the presence of a dark cloud with a physical dimension of $0.33\times 0.04$ pc at the distance of 4.23 kpc, likely responsible for the  CO ice absorption features observed in the high-extinction region at the end of the arch. Considering  the CO ice candidates sources, for which $A_V$ are between 20 and 50, we estimated a mass range for this nebula of approximately 5 to 11 $M_\odot$. From this image, we see the overlap between the dark cloud and a droplet, a structure associated with the cluster. This allows us to place this dark nebula within the cluster's environment. In addition, the F187N and F405N narrowband images show no $\text{Pa}\alpha$ or $\text{Br}\alpha$ emission along the cloud, which typically trace the ionized boundaries of clouds subjected to photodissociation by UV photons. This absence could imply a geometry in which the observed nebular region is either far enough from the intense extreme-UV (EUV) radiation of Westerlund~1's massive stars, or it is the shielded back side of the cloud seen along our line of sight. Its location in the foreground of the cluster is further supported by the dark nebula’s overlap with bright polycyclic aromatic hydrocarbon emission. Together, these geometric and physical constraints support a location of the dark nebula in the Westerlund 1 environment, possibly toward the foreground side of the cluster, although the distance degeneracy cannot be fully removed without independent kinematic or spectroscopic constraints.

Regarding the origin of this dark cloud, we cannot yet provide a definitive explanation. Based on its physical properties and local environment, three main scenarios can be considered, which require further observations to be confirmed or ruled out:
\begin{itemize}
    \item Material ejected by the yellow supergiant W 265 during multiple mass-loss events which is blowing away from the cluster environment; 
    \item Fragmentation of the arch structure under the intense influence of cluster feedback. This interaction would account for its resemblance to a cometary Bok globule, explaining its highly asymmetric shape and high extinction.
    \item Compact remnant of primordial material left over from the initial formation of Wd1. Its high density and cold temperatures are highly characteristic of the dense cores of infrared dark clouds, although its survival for several Myr in the Westerlund 1 environment would be particularly remarkable.
\end{itemize}

\begin{acknowledgements}

This work is based on observations made with the NASA/ESA/CSA James Webb Space Telescope. The data were obtained from the Mikulski Archive for Space Telescopes at the Space Telescope Science Institute, which is operated by the Association of Universities for Research in Astronomy, Inc., under NASA contract NAS 5-03127 for JWST. These observations are associated with program GO-1905, P.I.: Guarcello.

This research was supported by the International Space Science Institute (ISSI) in Bern, through ISSI International Team project (Effects of the star-forming environment on the low-mass star formation and early stellar evolution, 25-369).

V.A.-A. and M.G.G. acknowledge support from the INAF grants 1.05.12.05.03 and 1.05.24.07.02.

A.B. acknowledges support from the Deutsche Forschungsgemeinschaft (DFG, German Research Foundation) under Germany's Excellence Strategy – EXC 2094 – 390783311.

R. B. acknowledges support by
the INAF Mini-Grant “Physical properties of Accreting young stellar objects: exploration of their light Curves and Emission (PACE)”.

K.M. acknowledges support from the Fundação para a Ciência e a Tecnologia (FCT) through the CEEC-individual contract 2022.03809.CEECIND, and grant UID/04434/2023.

A. S. Tramuto and R. Bonito acknowledge support by the Rubin LSST Discovery Alliance Science Catalyst Grant PREVIEW (PI: Bonito).
\end{acknowledgements}
\bibliographystyle{aa} 
\bibliography{refs}
\begin{appendix}

\section{Narrowband images of NIRCam}
\label{Appendice_A}
In this appendix, we show the JWST/NIRCam narrowband images, in the F164N, F212N, F323N, F405N, and F466N filters, of Westerlund~1. 

\begin{figure}[ht!]
    \centering
    \includegraphics[width=\columnwidth]{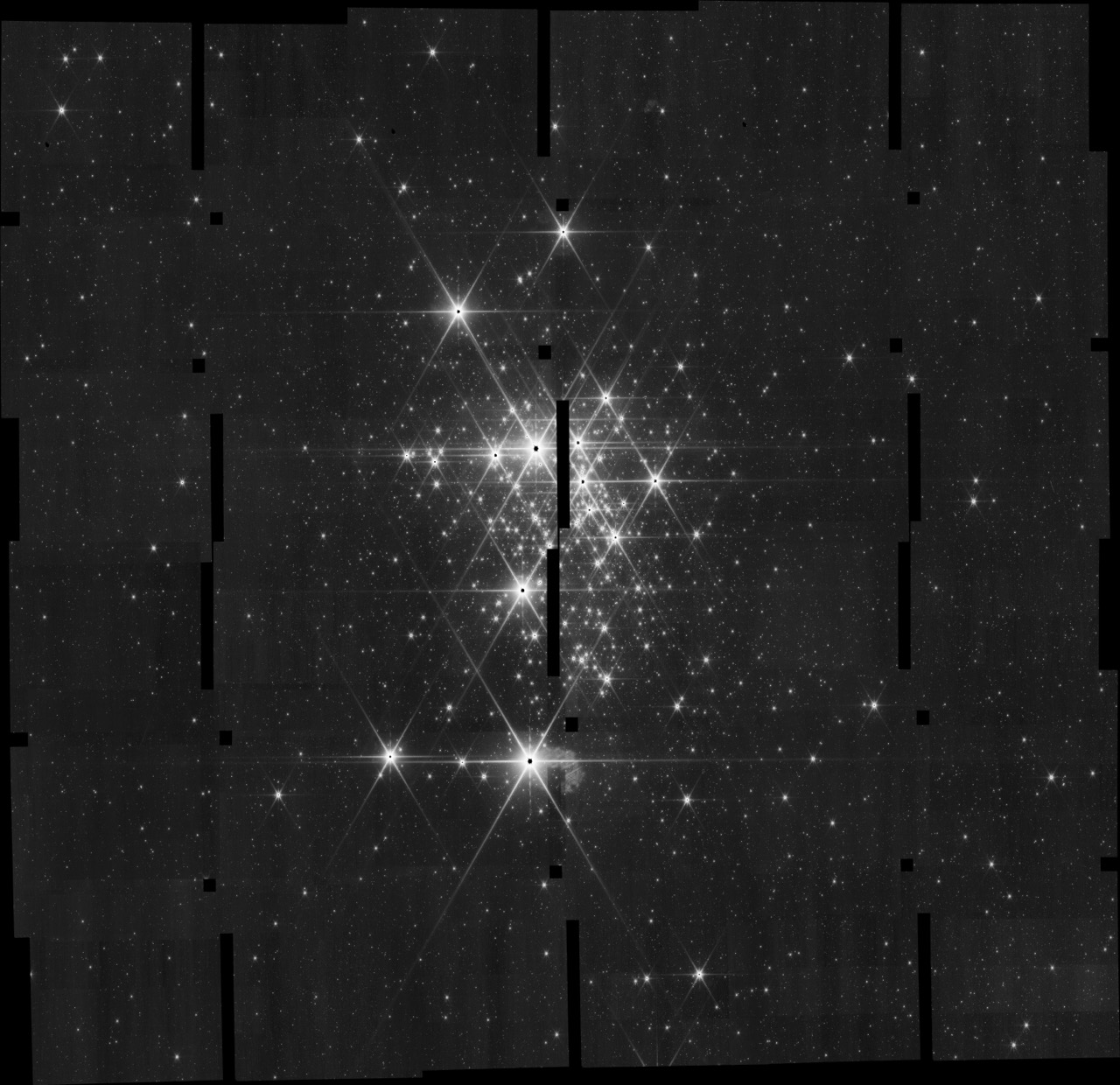}
    \caption{NIRCam image of Westerlund 1 in the F164N filter.}
    \label{F164N}
\end{figure}

\begin{figure}[ht!]
    \centering
    \includegraphics[width=\columnwidth]{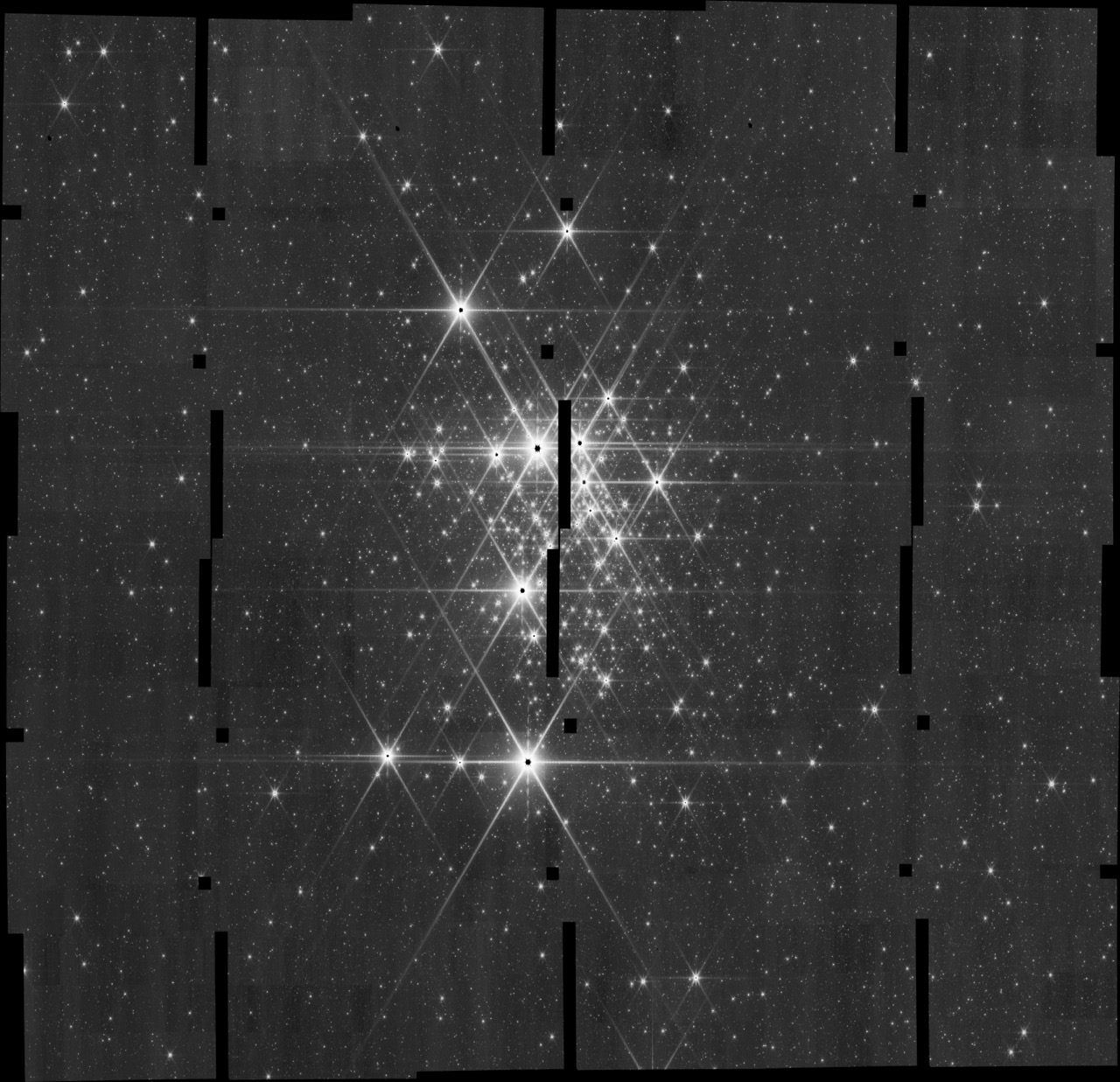}
    \caption{NIRCam image of Westerlund 1 in the F212N filter.}
    \label{F212N}
\end{figure}

\begin{figure}[ht!]
    \centering
    \includegraphics[width=\columnwidth]{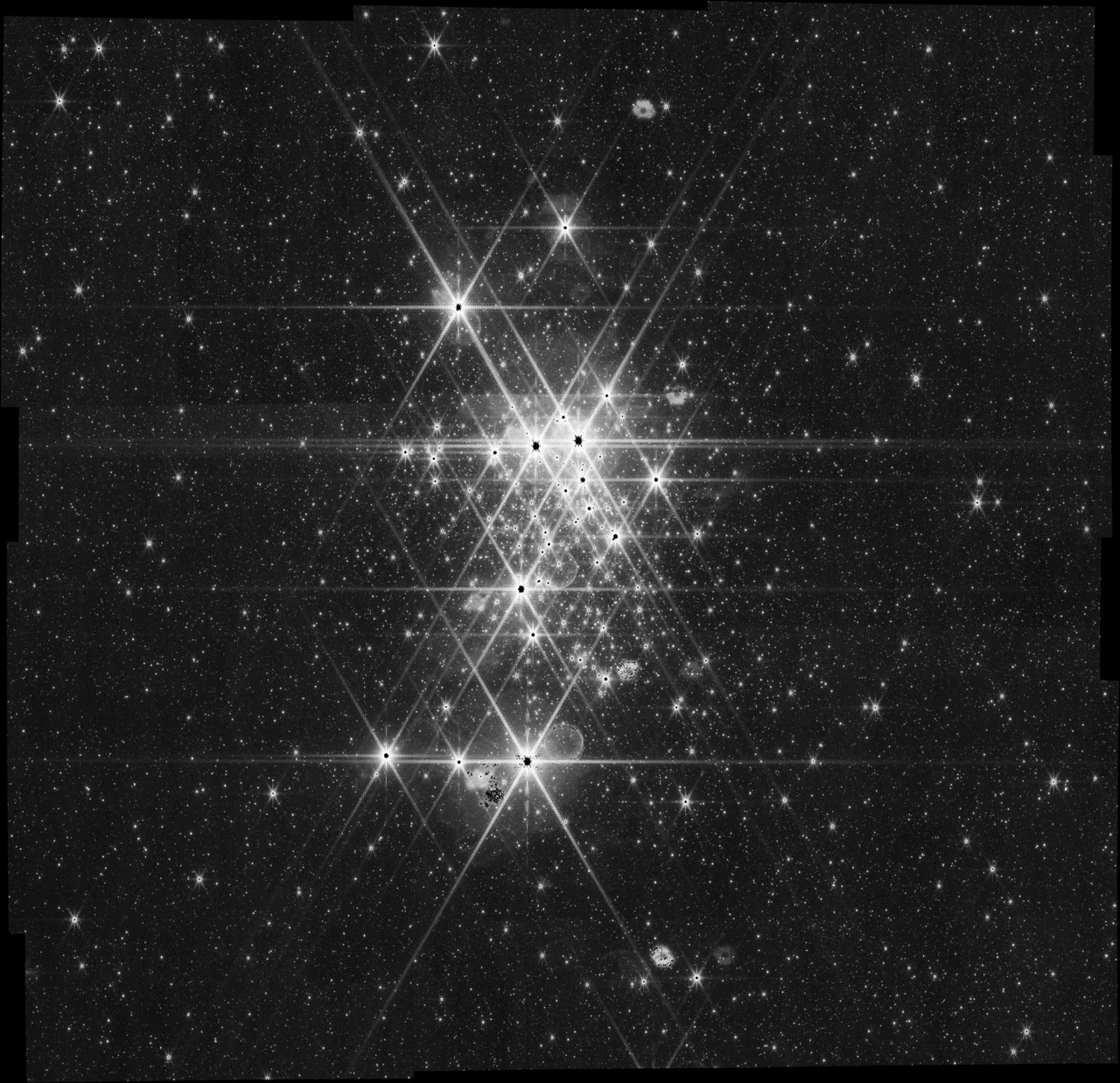}
    \caption{NIRCam image of Westerlund 1 in the F323N filter.}
    \label{F323N}
\end{figure}

\begin{figure}[ht!]
    \centering
    \includegraphics[width=\columnwidth]{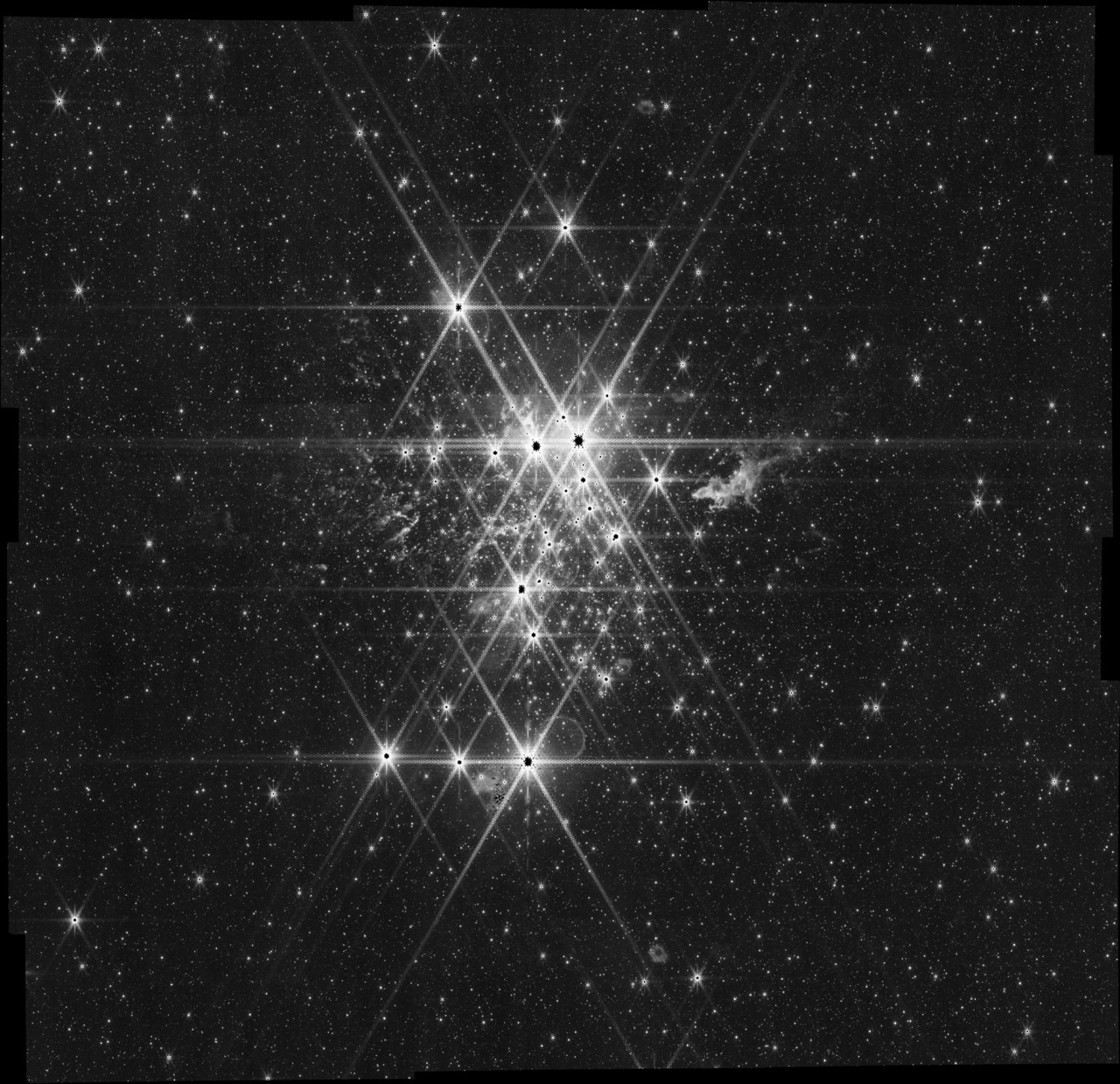}
    \caption{NIRCam image of Westerlund 1 in the F405N filter.}
    \label{F405N}
\end{figure}

\begin{figure}[ht!]
    \centering
    \includegraphics[width=\columnwidth]{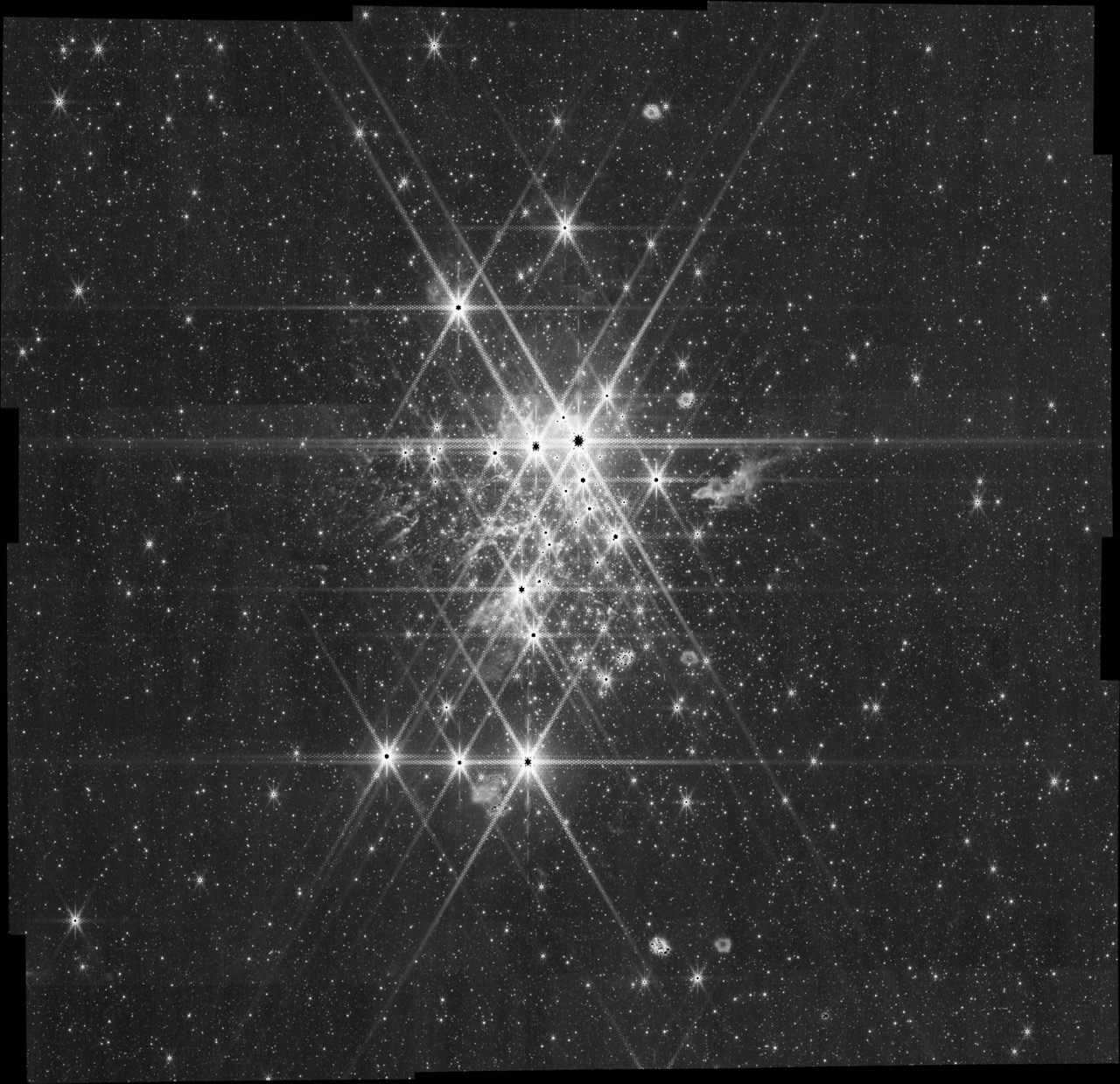}
    \caption{NIRCam image of Westerlund 1 in the F466N filter.}
    \label{F466N}
\end{figure}
\FloatBarrier

\section{Magnitude distribution of narrow filters}
\label{Appendix_B}
This appendix presents the magnitude distributions for the sources detected in the narrowband filters that are included in the final cross-matched catalog. In each plot, a dashed red line indicates the magnitude of a $0.5~\text{M}_\odot$ star, derived from a 5~Myr PARSEC isochrone assuming a distance of 4.23~kpc and an $A_V = 10$~mag.
\begin{figure}[ht!]
    \centering
    \includegraphics[width=\columnwidth]{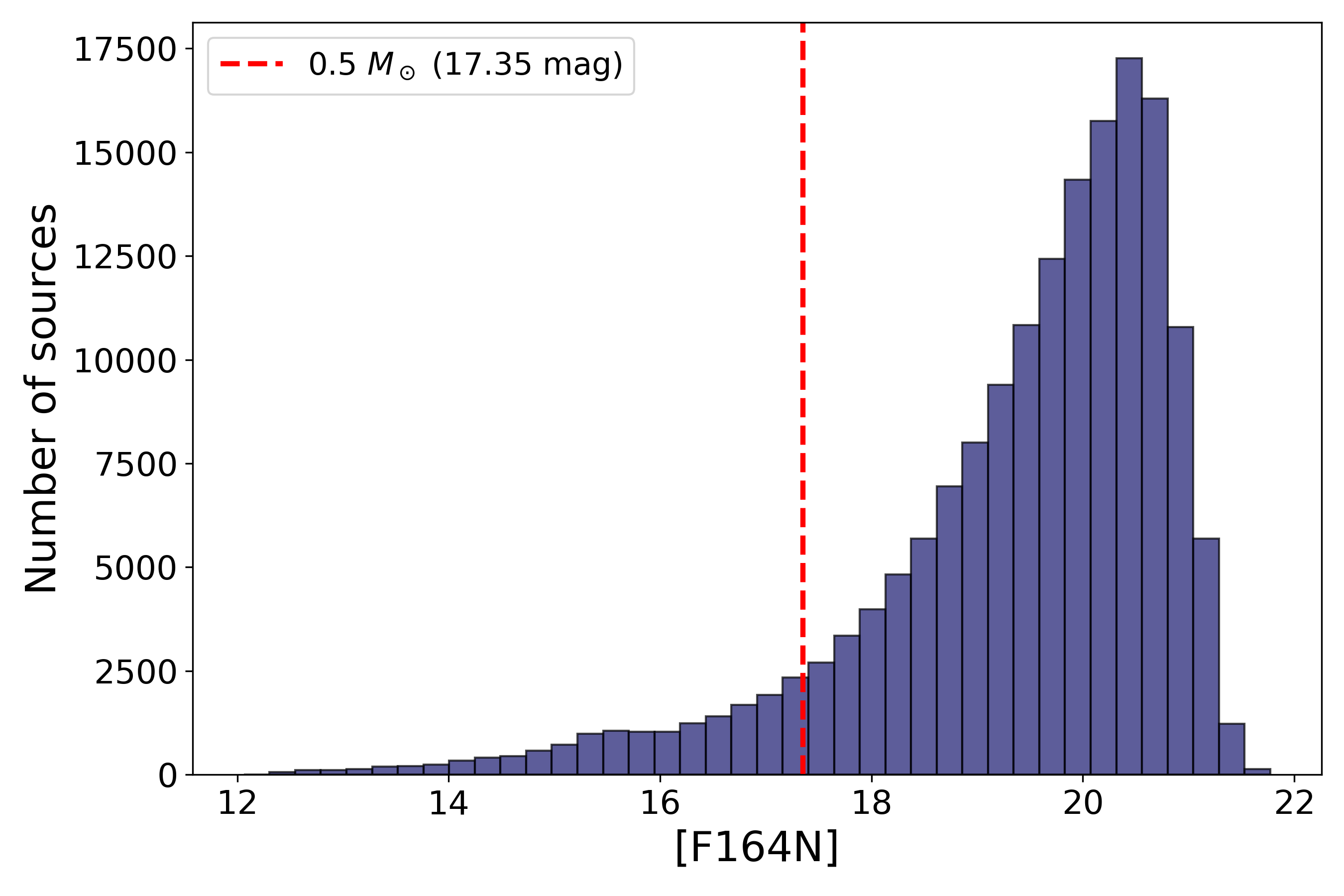}
    \caption{Magnitude distribution of the sources in the F164N filter. The vertical red dashed line marks the $0.5\,M_{\odot}$ mass limit derived from a PARSEC isochrone, adjusted for a distance of $d = 4230\,\text{pc}$ and an extinction of $A_V = 10\,\text{mag}$.}
    \label{histogram_F164N}
\end{figure}

\begin{figure}[ht!]
    \centering
    \includegraphics[width=\columnwidth]{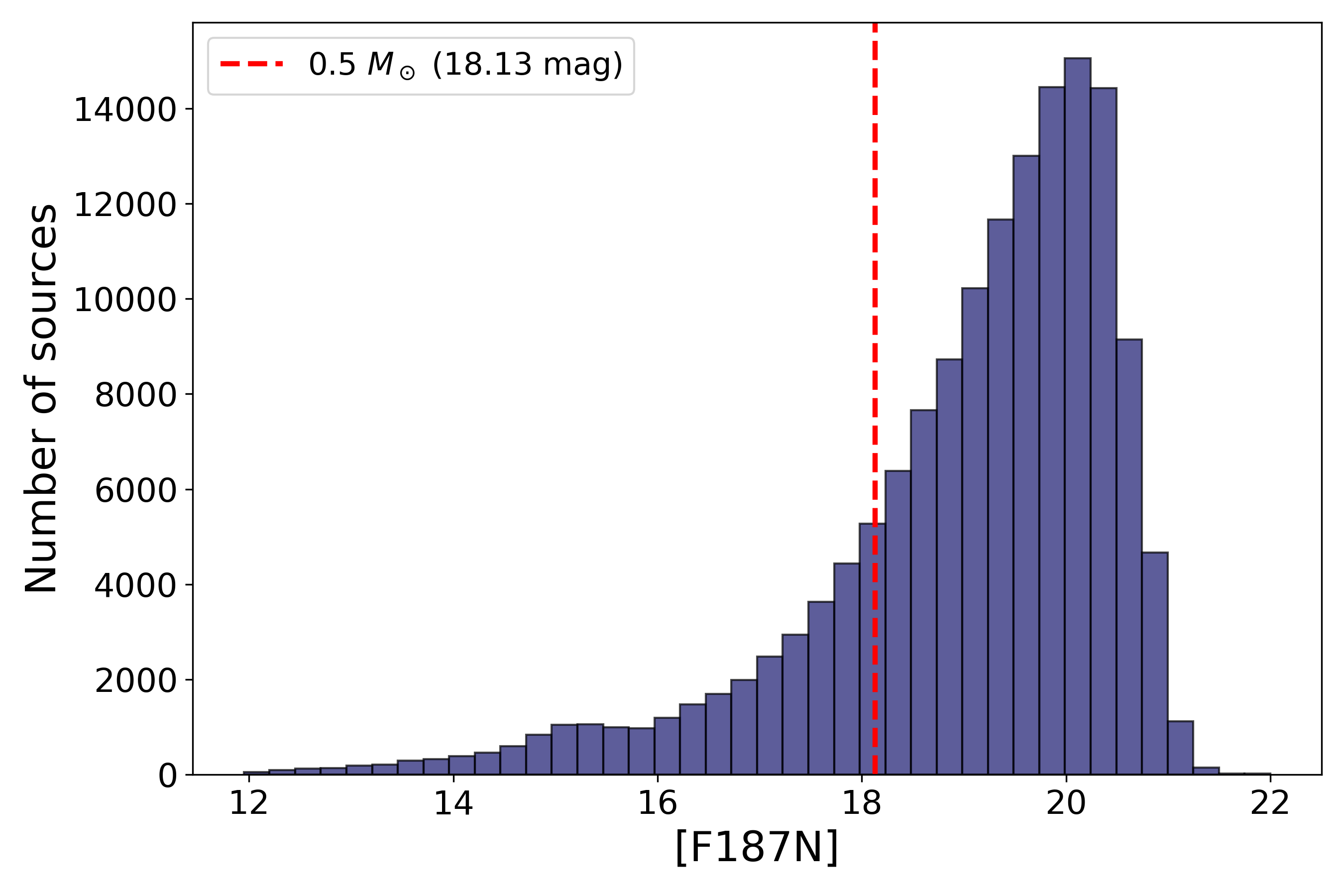}
    \caption{Magnitude distribution of the sources in the F187N filter.}
    \label{histogram_F187N}
\end{figure}

\begin{figure}[ht!]
    \centering
    \includegraphics[width=\columnwidth]{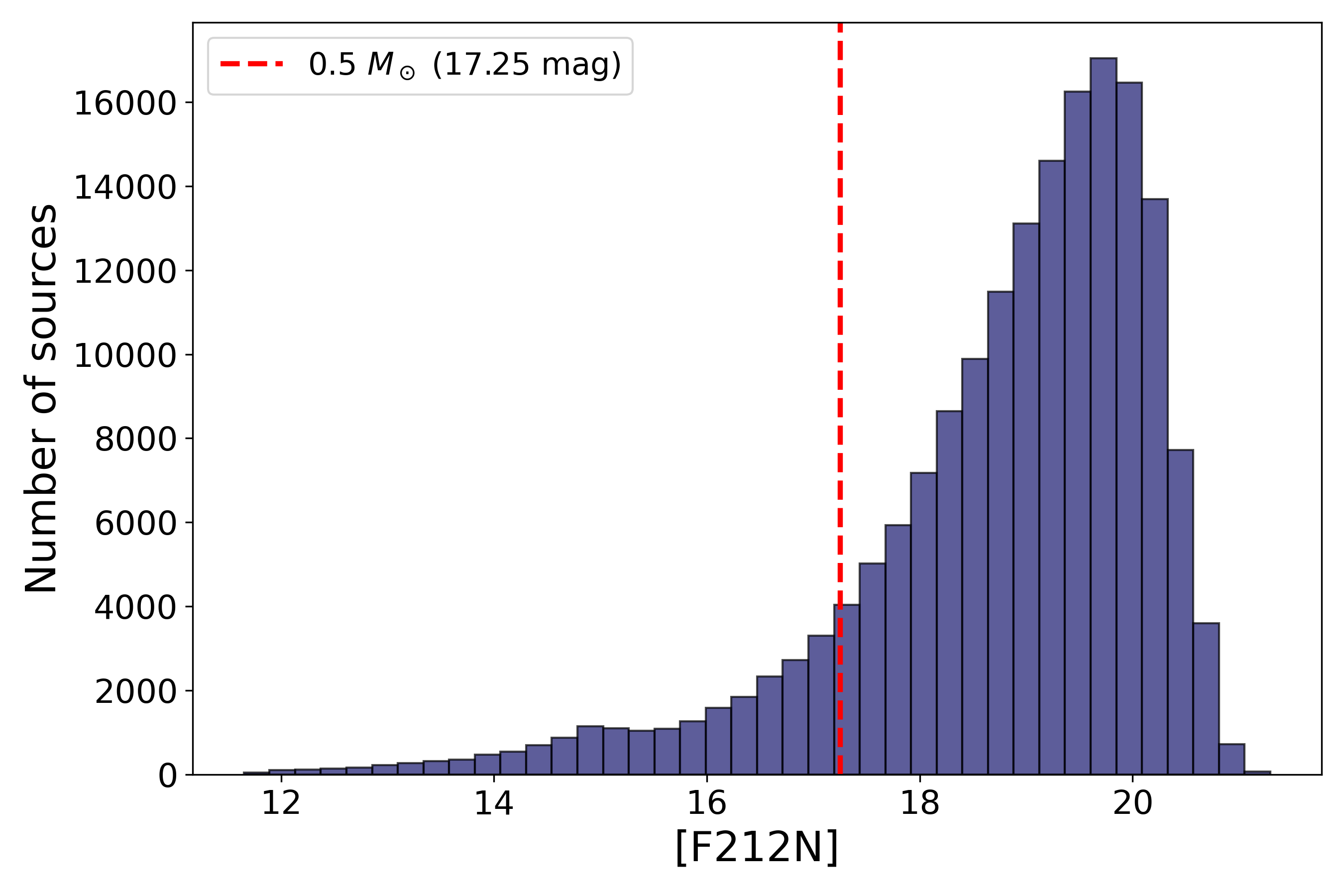}
    \caption{Magnitude distribution of the sources in the F212N filter.}
    \label{histogram_F212N}
\end{figure}

\begin{figure}[ht!]
    \centering
    \includegraphics[width=\columnwidth]{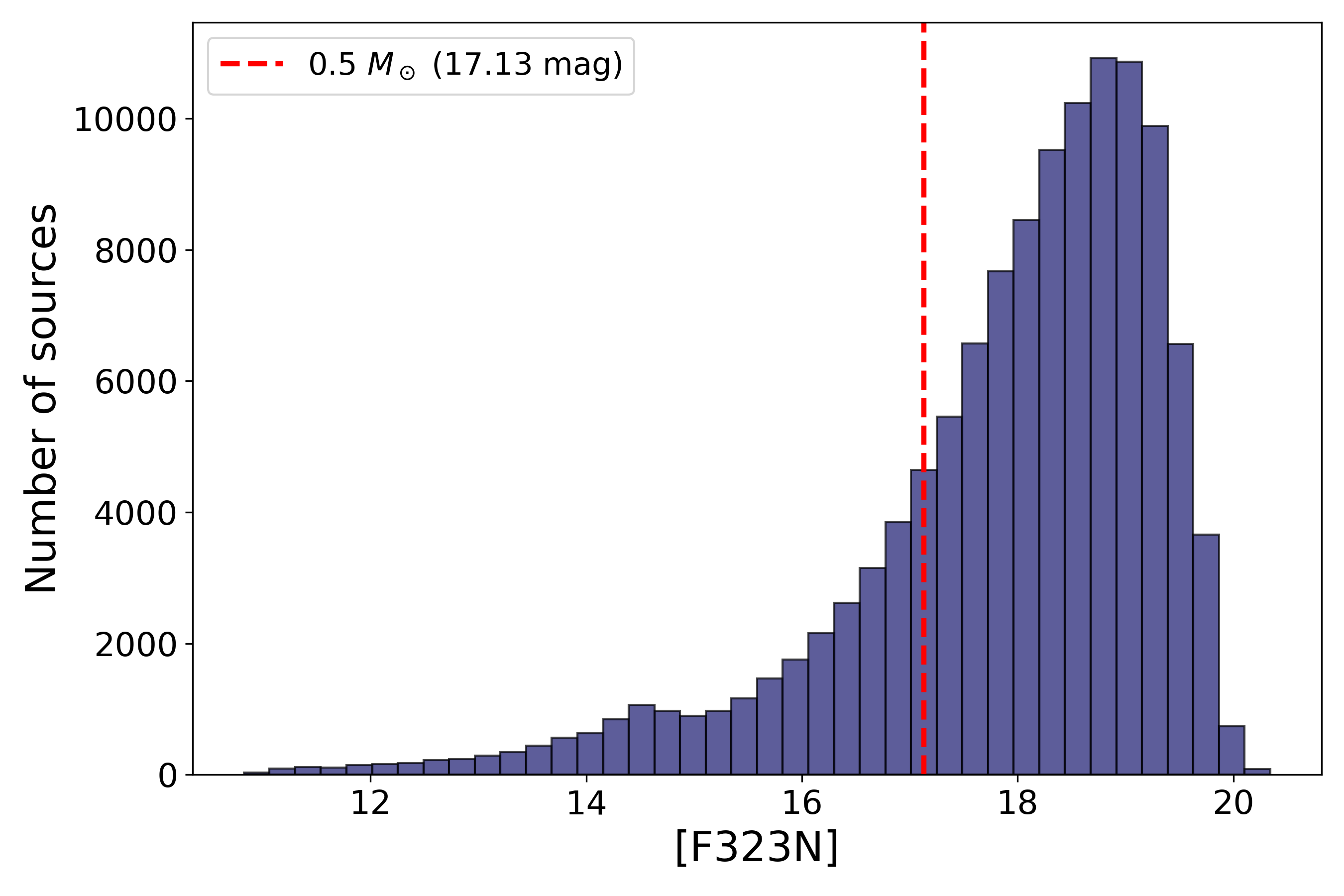}
    \caption{Magnitude distribution of the sources in the F323N filter.}
    \label{histogram_F323N}
\end{figure}

\begin{figure}[ht!]
    \centering
    \includegraphics[width=\columnwidth]{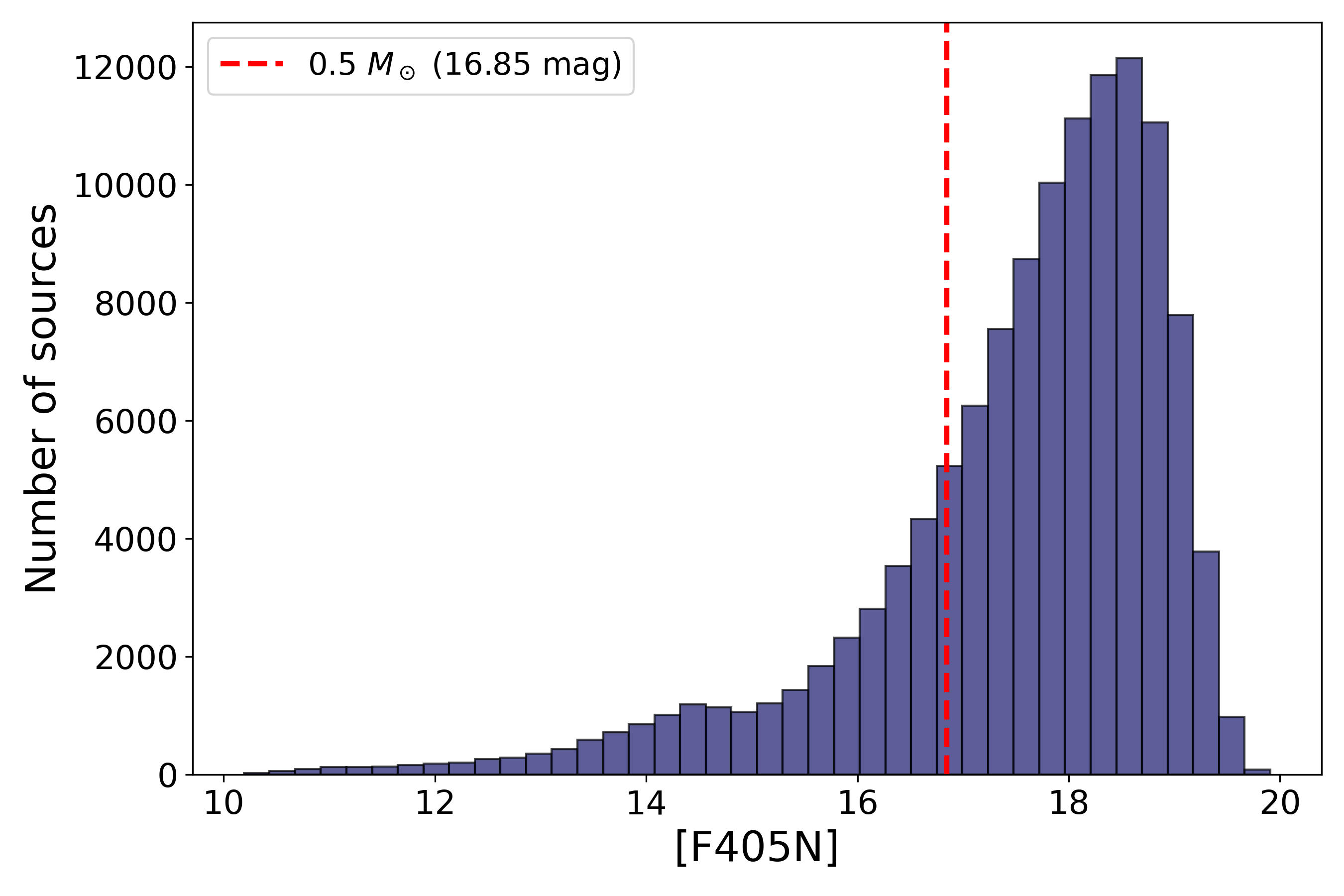}
    \caption{Magnitude distribution of the sources in the F405N filter.}
    \label{histogram_F405N}
\end{figure}

\begin{figure}[ht!]
    \centering
    \includegraphics[width=\columnwidth]{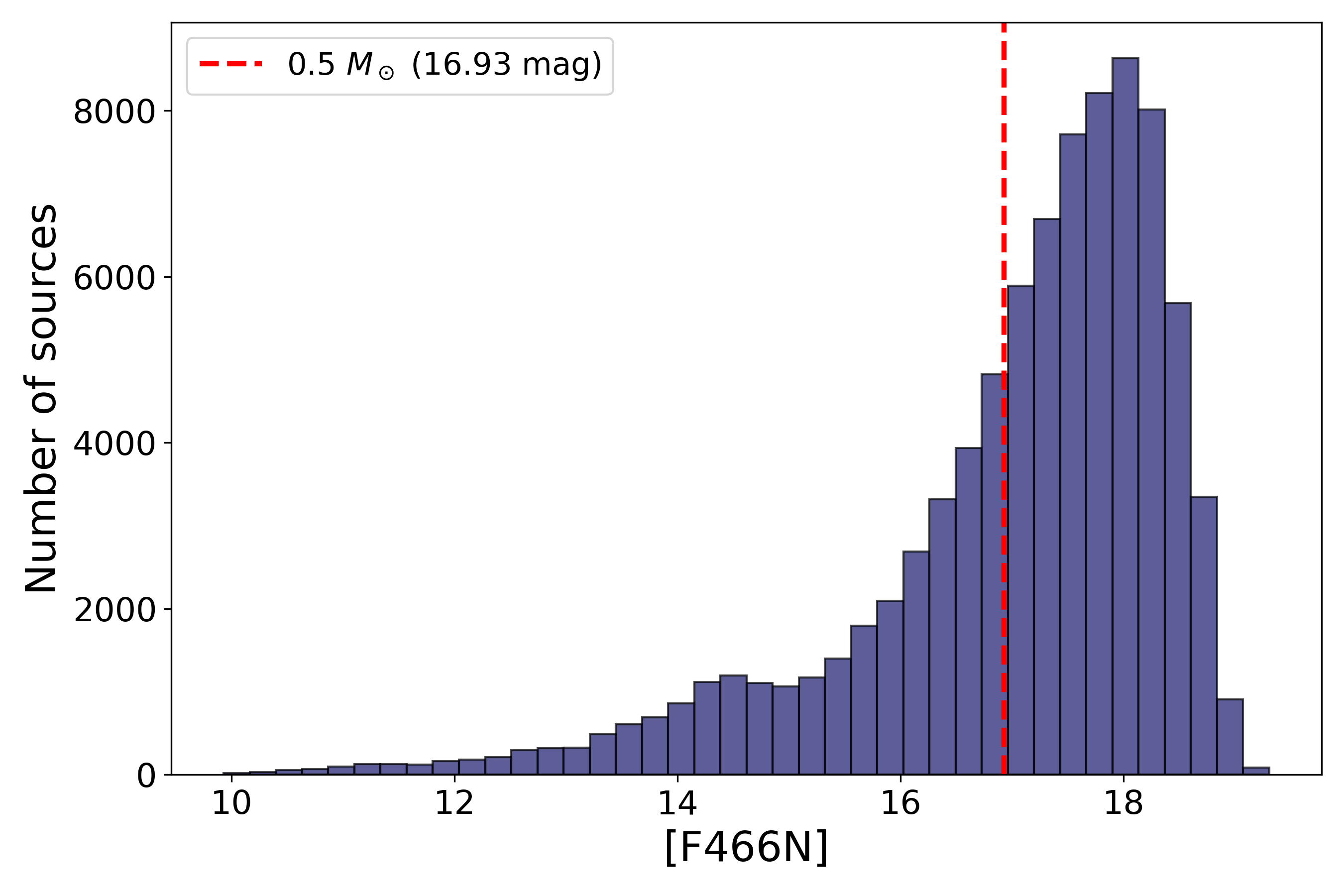}
    \caption{Magnitude distribution of the sources in the F466N filter.}
    \label{histogram_F466N}
\end{figure}

\FloatBarrier

\section{Comparison of Damineli and Wang \& Chen extinction laws}
\label{Appendice_C}

In Fig.~\ref{CCD_ext_law}, we show the [F277W]-[F444W] versus [F150W]-[F200W] color-color diagram (CCD), color-coded by density. To compare the \citet{Daminelli} extinction law, which is defined for the Wd1 line of sight, with the extinction law derived by \citet{WC24}, we plot two extinction vectors with continuous lines, both scaled to $A_V=40$~mag, and two PARSEC isochrones at 5~Myr with dashed lines, shifted assuming an extinction of $A_V=10$~mag.

The red vector is derived using the extinction law from \citet{Daminelli}, obtained specifically for the direction of Wd1. They found that the interstellar medium along this line of sight deviates from the standard Galactic behavior, yielding an extinction ratio of $R_V=2.5$. This law is valid in the wavelength range $0.4~\mu\text{m} < \lambda < 4.8~\mu\text{m}$. We computed the absolute extinction $A_\lambda$ for the JWST filters by scaling the $K_s$-band extinction ($\lambda_{K_s}=2.159~\mu\text{m}$) and adopting the specific ratio $A_V/A_{K_s}=14.95$,

$$
A_\lambda=\frac{A_V}{14.95}
\left(\frac{\lambda}{\lambda_{K_s}}\right)^{-2.13}.
$$

\begingroup

For comparison, the orange vector is derived using the extinction law of \citet{WC24}, based on JWST/NIRSpec spectroscopy and covering the wavelength range $0.6$--$5.3~\mu\text{m}$. We adopted their mean near-infrared power-law index, $\alpha=1.98$. For this value of $\alpha$, \citet{WC24} provide the extinction coefficients normalized to the F200W band ($A_\lambda/A_{F200W}$), for the JWST/NIRCam filters. For the filters used in this CCD, these ratios are

$$
\frac{A_{F150W}}{A_{F200W}}=1.750\qquad
\frac{A_{F200W}}{A_{F200W}}=1.000
$$

$$
\frac{A_{F277W}}{A_{F200W}}=0.524\qquad
\frac{A_{F444W}}{A_{F200W}}=0.193.
$$

To express this extinction law with respect to the V band, we used the normalization $A_{F200W}/A_V=0.0919$ derived by \citet{WC2019}. The extinction in each filter is therefore computed as

$$
A_\lambda =
A_V
\left(\frac{A_{F200W}}{A_V}\right)_{\mathrm{Wang\,\&\,Chen\,2019}}
\left(\frac{A_\lambda}{A_{F200W}}\right)_{\mathrm{Wang\,\&\,Chen\,2024}}.
$$

In the CCD in Fig.~\ref{CCD_ext_law}, we plot a 5~Myr PARSEC isochrone with a dashed green line and a 3~Gyr PARSEC isochrone with a dotted red line, both at $A_V=0$. This is done to show that the analysis performed in Sect.~\ref{spatial_distribution_chapter} does not depend on the age of the selected isochrone, because in the region of the diagram considered for our analysis, the tracks exhibit the same horizontal section.

\begin{figure}[ht!]
    \centering
    \includegraphics[width=\columnwidth]{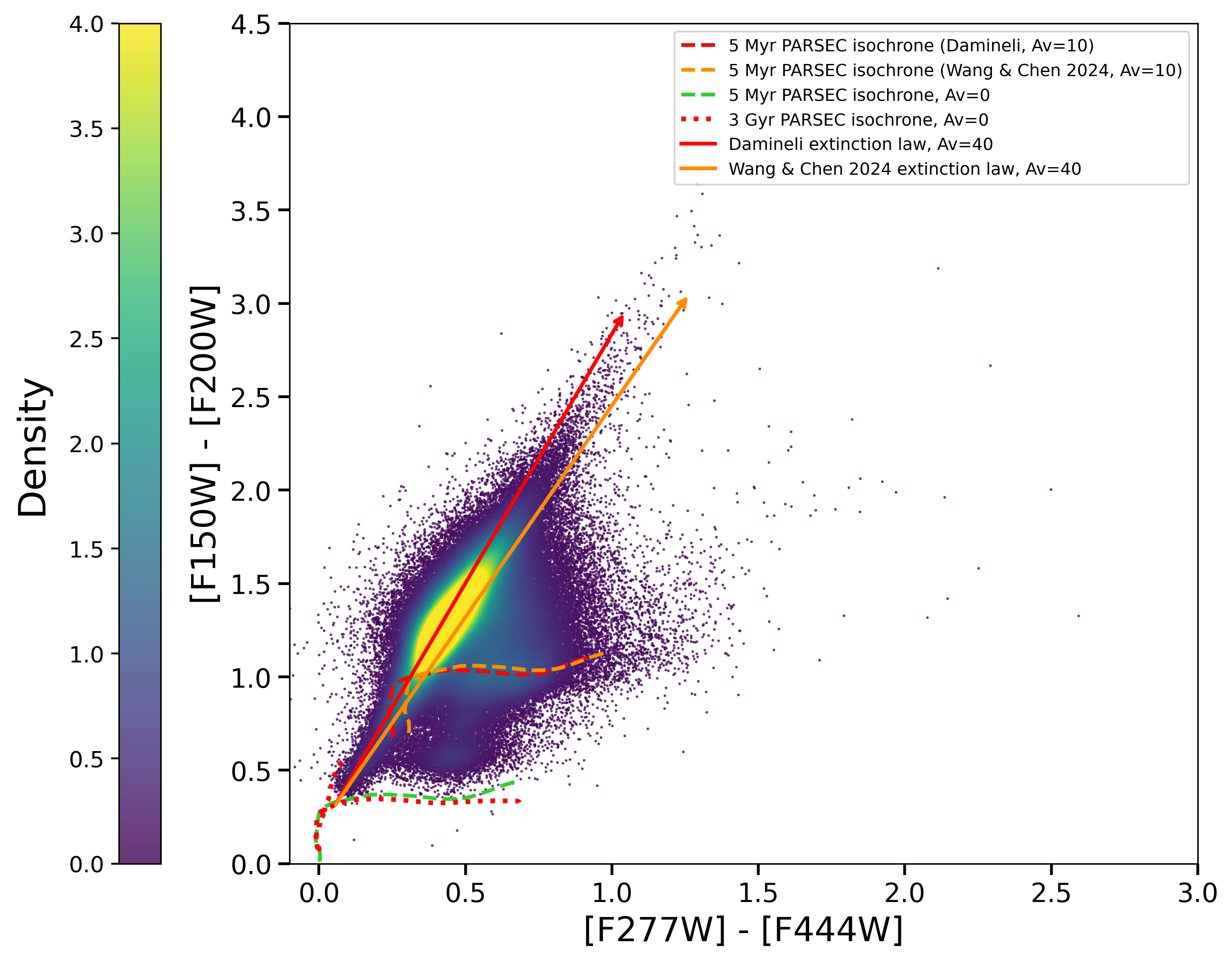}
    \caption{[F277W]-[F444W] vs. [F150W]-[F200W] CCD. The sources are color-coded by density. The red arrow represents the extinction vector at $A_V=40$~mag computed using the Damineli extinction law, whereas the red dashed line represents a 5~Myr PARSEC isochrone at $A_V=10$~mag computed using the same law. The orange arrow and dashed line show the corresponding extinction vector and isochrone derived using the Wang \& Chen (2024) extinction law with $\alpha=1.98$. At $A_V=0$, the dashed green line represents the 5~Myr PARSEC isochrone, while the dotted red line represents the 3~Gyr PARSEC isochrone.}
    \label{CCD_ext_law}
\end{figure}

\endgroup

\FloatBarrier
\section{Bayesian information criterion}
\label{Appendix_D}
To determine the optimal number of populations in the analysis performed in Sect.~\ref{spatial_distribution_chapter}, using Gaussian mixture models to describe the color distribution of the interstellar medium, we adopted the Bayesian information criterion. It is defined as
$$\text{BIC} = k \ln(n) - 2 \ln(\hat{L}),$$
where $\hat{L}$ is the maximized value of the likelihood function of the model, $n$ is the number of sources, and $k$ is the number of free parameters estimated by the model. 

\begin{figure}[ht!]
    \centering
    \includegraphics[width=\columnwidth]{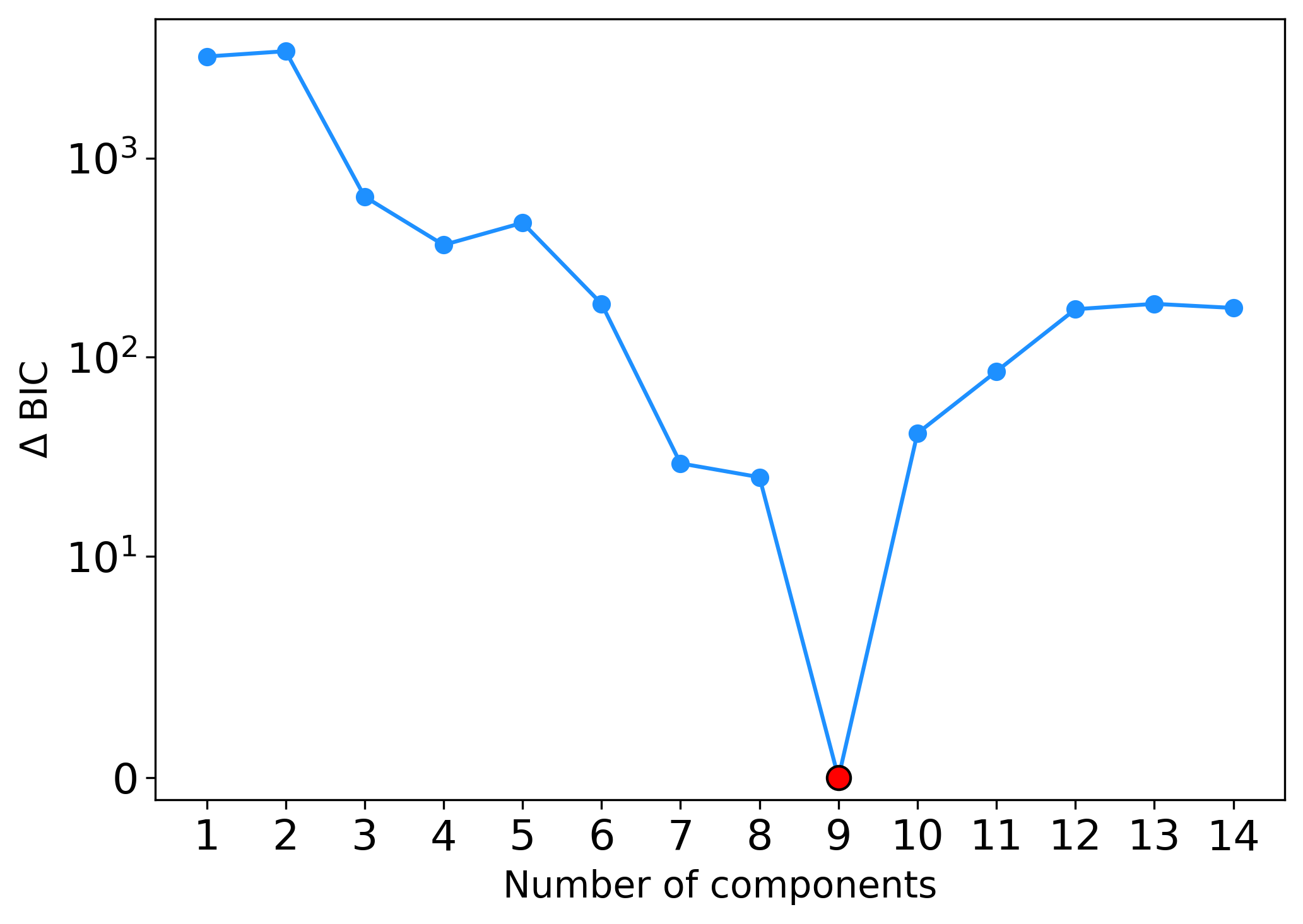}
    \caption{Evolution of the Bayesian Information Criterion (BIC) score as a function of the number of Gaussian Mixture Model components. The y-axis shows the $\Delta$BIC calculated with respect to the $K=9$ model, which represents the minimum BIC value (indicated by the red dot).}
    \label{BIC}
\end{figure}

In Fig.~\ref{BIC}, we show the $\Delta\text{BIC}$ score calculated with respect to the model with the lowest score, corresponding to the configuration with $K=9$, as indicated by the red dot. The choice to adopt the nine Gaussian model is not based exclusively on it having the absolute minimum BIC value, but is further justified by the fact that the difference in the BIC score between this configuration and the other models is greater than 10. Such a significant delta strongly penalizes models with fewer components, thereby ruling out underfitting while establishing $K=9$ as the statistically optimal description of the data\footnote{\url{https://hea-www.harvard.edu/astrostat/Stat310_0910/dr_20100323_mle.pdf}}.
\end{appendix}
\end{document}